\documentclass[lettersize,journal]{IEEEtran}
\usepackage{amsmath,amsfonts}
\usepackage{amssymb}
\usepackage{amsthm} 
\usepackage{array}
\usepackage{cite}
\usepackage[caption=false,font=footnotesize]{subfig}
\usepackage[colorlinks,urlcolor=blue,linkcolor=blue,citecolor=blue]{hyperref}
\usepackage{textcomp}
\usepackage{stfloats}
\usepackage{url}
\usepackage{verbatim}
\usepackage{graphicx}
\usepackage{xcolor}
\usepackage{algorithm}
\usepackage{enumitem}
\usepackage{svg}
\usepackage[parent]{overpic}
\usepackage{flushend}
\usepackage{braket}
\usepackage{bbm}
\usepackage{algpseudocode} % provides \State, \Repeat, \Until
\newtheorem{lemma}{Lemma}  % Define lemma environment
\newtheorem{proposition}{Proposition}

\renewcommand{\IEEEproofindentspace}{0pt}

\usepackage{balance}

\def\BibTeX{{\rm B\kern-.05em{\sc i\kern-.025em b}\kern-.08em
    T\kern-.1667em\lower.7ex\hbox{E}\kern-.125emX}}

\begin{document}

\title{Purification-Aware Entanglement Distribution in Multi-Connected Wireless Quantum Networks}

\author{Kavini Thenuwara, Shiva Kazemi Taskooh, and Ekram Hossain 
   \thanks{ A part of this work has been accepted for presentation at the IEEE Globecom conference, 2026 \cite{thenuwara2026entanglement}.\\
   K. Thenuwara, S. Kazemi Taskooh, and E. Hossain are with the Department of Electrical and Computer Engineering, University of Manitoba, Winnipeg, Manitoba, Canada (e-mail: kavinithenuwara@gmail.com, \{shiva.kazemitaskooh,ekram.hossain\}@umanitoba.ca).}}
\maketitle

\begin{abstract}
    Entanglement distribution over wireless free-space optical (FSO) links is limited by photon-delivery losses, finite entanglement-generation and quantum-memory resources, and stringent fidelity requirements. Multi-connectivity can increase the delivered entanglement rate by allowing a quantum user (QU) to receive entanglement from multiple quantum base stations (QBSs), while purification can make otherwise unusable low-fidelity links feasible. These mechanisms are inherently coupled because purification improves fidelity at the expense of entangled-pair consumption and memory occupancy, which can reduce the resources available for increasing the delivered entanglement rate. We investigate this coupling in a terrestrial FSO quantum network with multi-connected QUs. Specifically, we develop a purification-aware model that captures memory dephasing, flying-qubit depolarization, multi-round Deutsch--Ekert--Jozsa--Macchiavello--Popescu--Sanpera (DEJMPS) purification, and inter-round decoherence, and formulate a total delivered entanglement-rate maximization problem over QBS--QU associations, generation rates, and purification rounds under rate, fidelity, generation-capacity, memory-capacity, and connectivity constraints. We show that the minimum feasible number of purification rounds is optimal for each eligible link and can be determined independently, reducing the remaining design to an NP-hard joint association and rate-allocation problem. We then develop an alternating optimization (AO) framework that combines linear programming for rate allocation with a quadratic unconstrained binary optimization (QUBO)-based association step solved using quantum-inspired discrete simulated bifurcation (dSB). Simulations show that allowing up to three QBS associations per QU increases the total delivered entanglement rate by approximately $22\%$--$37\%$ over single-connectivity, while AO-dSB remains within approximately $4.1\%$ of the optimal solution and outperforms the classical AO benchmark.
\end{abstract}


%-
\section{Introduction}\label{introduction}

    \IEEEPARstart{Q}{uantum} networks distribute entanglement between remote quantum devices, enabling applications such as distributed quantum computing, quantum teleportation, and entanglement-based quantum key distribution \cite{ekert1991quantum,bennett1993teleporting,main2025distributed}. Supporting these applications requires entangled pairs to be delivered with sufficient rates and fidelities, which calls for coordinated management of entanglement sources, quantum links, and quantum memories \cite{wehner2018quantum}. Unlike classical information, an unknown quantum state cannot be perfectly copied, preventing quantum networks from relying on conventional replication and regeneration mechanisms. Moreover, probabilistic entanglement generation and distribution, limited quantum-memory capacities, and memory decoherence introduce resource-allocation challenges that are fundamentally different from those in classical networks \cite{taskoohtutorial}.

    Free-space optical (FSO) links provide a promising means of wireless quantum access in environments where deploying optical fiber is difficult or costly \cite{chehimi2025reconfigurable}. In the architecture considered in this work, quantum base stations (QBSs) generate entangled pairs, retain one qubit of each pair in local quantum memory, and transmit the other qubit to associated quantum users (QUs) over FSO links. Under single-connectivity, the entanglement rate available to a QU can be limited by the resources and channel conditions of its serving QBS even when other QBSs have available capacity. Multi-connectivity can alleviate this limitation by allowing a QU to receive entanglement from multiple QBSs. We focus on resource allocation over the FSO access network and assume that the QBSs are interconnected through a sufficiently provisioned quantum backbone, such that backbone capacity and entanglement-swapping operations do not constitute bottlenecks for the considered access-network allocation.

    FSO attenuation, atmospheric turbulence, and pointing errors reduce the probability of successful photon delivery and, consequently, the entanglement distribution rate, while imperfect state preparation, residual transmission errors, and memory decoherence degrade the fidelity of the shared entangled pairs \cite{chehimi2025reconfigurable,bennett1996purification}. Since quantum applications can impose heterogeneous and potentially stringent fidelity requirements, some distributed pairs may require fidelity enhancement before they can be used. Entanglement purification addresses this problem by consuming multiple noisy entangled pairs to probabilistically produce fewer pairs with higher fidelity through local operations and classical communication. For Bell-diagonal two-qubit states, recurrence purification can be applied when the state contains a dominant Bell component exceeding one half under ideal local operations \cite{bennett1996purification,dur2007entanglement}. Each purification round, however, consumes entangled pairs, incurs classical-communication latency, and exposes stored qubits to additional memory decoherence, thereby creating a fundamental trade-off between fidelity enhancement and the rate of usable entanglement. In a multi-connected network, this trade-off is further coupled with association and source-rate decisions because different QBS--QU links exhibit different distribution probabilities, received-state fidelities, and memory-decoherence conditions. Consequently, association, entanglement generation rate, and number of purification rounds must be jointly determined while accounting for purification yield, latency, and quantum-memory consumption.
%-
\subsection{Prior Works}

    Research relevant to this paper spans three areas: entanglement distribution and resource allocation in wireless quantum networks, entanglement purification protocols, and purification-aware entanglement distribution.
    
    Entanglement distribution in wireless quantum networks was investigated under various architectures and physical constraints. For instance, the work in \cite{Iacovelli2025} studied unmanned aerial vehicle (UAV)-assisted reconfigurable intelligent surface (RIS) deployment for FSO entanglement distribution and optimized UAV locations under fidelity and association constraints. For terrestrial FSO networks, the authors in \cite{chehimi2025reconfigurable} jointly optimized entanglement distribution and RIS placement while satisfying users' rate and fidelity requirements. Joint QBS--QU association and generation-rate allocation under fidelity, memory, and rate constraints was formulated as a case study in \cite{taskoohtutorial}, and dual-connectivity, in which each QU associates with up to two QBSs, was investigated in our preliminary work \cite{thenuwara2026entanglement}. These works, however, did not consider purification; hence, links that failed to satisfy the required fidelity could not be selected under their respective formulations.
    
    Entanglement purification improves the quality of shared entanglement through local operations and classical communication. The foundational protocol in \cite{bennett1996purification} obtained fewer high-fidelity pairs from multiple noisy pairs. Subsequent studies examined purification under practical timing and memory constraints: optimistic purification was investigated in \cite{mobayenjarihani2023optimistic} to reduce waiting for classical confirmation, \cite{vasan2025entanglement} evaluated purification with finite-latency classical communication and memory decoherence, and \cite{zang2025entanglement} studied improvement conditions for non-identical input pairs and purification timing under decoherence. These works primarily characterized purification at the protocol or link level rather than its interaction with network-wide resource allocation.
    
    Purification-aware entanglement distribution incorporates these operations into scheduling, routing, and resource allocation. Specifically, the work in \cite{jia2024entanglement} investigated purification scheduling and fidelity-constrained routing, \cite{xiao2024purification} optimized purification scheduling to maximize throughput, and \cite{ni2026joint} and \cite{11381419} jointly considered routing and purification to satisfy fidelity requirements and improve throughput, respectively. In repeater-based networks, the effects of purification, imperfect memories, and classical communication delays were studied in \cite{li2025simulation,razavi2009quantum}, and \cite{chehimi2025entanglement} jointly optimized quantum-switch resource allocation and entanglement distillation under rate and fidelity requirements. These works focused mainly on routing and scheduling over multi-hop networks or quantum-switch architectures. Finally, \cite{Yang2025} jointly considered RIS assignment, entanglement distribution, and purification in FSO quantum networks under fidelity requirements and limited network resources. However, each user was restricted to single-connectivity, so the aggregation of entanglement from multiple QBSs and its interplay with link-dependent purification costs were not addressed.
    
    \textit{To the best of our knowledge, no existing work has jointly optimized multi-connectivity and entanglement purification in a wireless quantum access network.} In this setting, purification can enlarge the set of usable QBS--QU links, while the required number of purification rounds, raw-pair consumption, and memory occupancy can differ across links. Consequently, these purification costs must be considered when jointly optimizing QBS--QU association and entanglement-generation rates under limited quantum resources.
    
%-
\subsection{Contributions and Paper Organization}

    In this paper, we investigate delivered entanglement-rate maximization in a terrestrial FSO network with multi-connectivity and entanglement purification. We jointly optimize QBS-QU association and entanglement-generation rates, while determining the required number of purification rounds for each eligible link, subject to QUs' minimum rate and fidelity requirements, QBS generation capacities, QBS and QU memory capacities, and connectivity constraints. The main contributions are as follows:
    
    \begin{itemize}[leftmargin=*]
    \item We develop a purification-aware entanglement distribution model for multi-connected FSO quantum networks that incorporates memory dephasing, flying-qubit depolarization, multi-round Deutsch–Ekert–Jozsa–Macchiavello–Popescu–Sanpera (DEJMPS)    purification, and inter-round decoherence. Using Bell-diagonal states, we characterize the resulting fidelity, purification success probabilities, expected pair yields, and average memory occupancy at both QBSs and QUs.
    
    \item We show that, under the considered model, the purification-round decision decouples from association and generation-rate allocation. The minimum feasible number of purification rounds is optimal for each eligible link and can be determined independently, after which purification enters the allocation problem through link-specific yield and memory coefficients. 
    
    \item We formulate the joint QBS--QU association and entanglement-generation-rate allocation problem under rate, fidelity, generation-capacity, memory-capacity, and connectivity constraints, and prove that it is NP-hard.
    
    \item We develop an alternating optimization (AO) framework that alternates between generation-rate allocation, solved as a linear program, and QBS--QU association, reformulated as a quadratic unconstrained binary optimization (QUBO) problem and solved using the quantum-inspired discrete simulated bifurcation (dSB) algorithm. 
    
    \item Through extensive simulations, we show that the proposed AO-dSB framework achieves solutions within approximately $4.1\%$ of the optimal Gurobi benchmark and outperforms the AO benchmark of~\cite{thenuwara2026entanglement}. Allowing each QU to associate with up to three QBSs improves the total delivered entanglement rate by approximately $22\%$--$37\%$ compared with single-connectivity, with only marginal additional gains from higher connectivity. We further characterize the effects of fidelity requirements, the maximum number of purification rounds, memory capacities, and generation capacities on network performance.
    \end{itemize}
    
    Compared with our preliminary work \cite{thenuwara2026entanglement}, which considered dual-connectivity without purification, this paper extends the architecture to multi-connectivity, introduces purification and memory-occupancy modeling, establishes the above structural results, and develops the AO-dSB framework.
    
    The rest of this paper is organized as follows. Section~\ref{sec:2} presents the system model, including the channel, entanglement distribution, and purification models. Section~\ref{sec:3} formulates the delivered entanglement-rate maximization problem and presents the proposed solution. Section~\ref{sec simulation} presents the simulation results, and Section~\ref{Conclusion} concludes the paper.
%-
\section{System Model and Assumptions}\label{sec:2}
%-
    \begin{figure}[t!]
        \centering
        \includegraphics[width=0.7\linewidth]{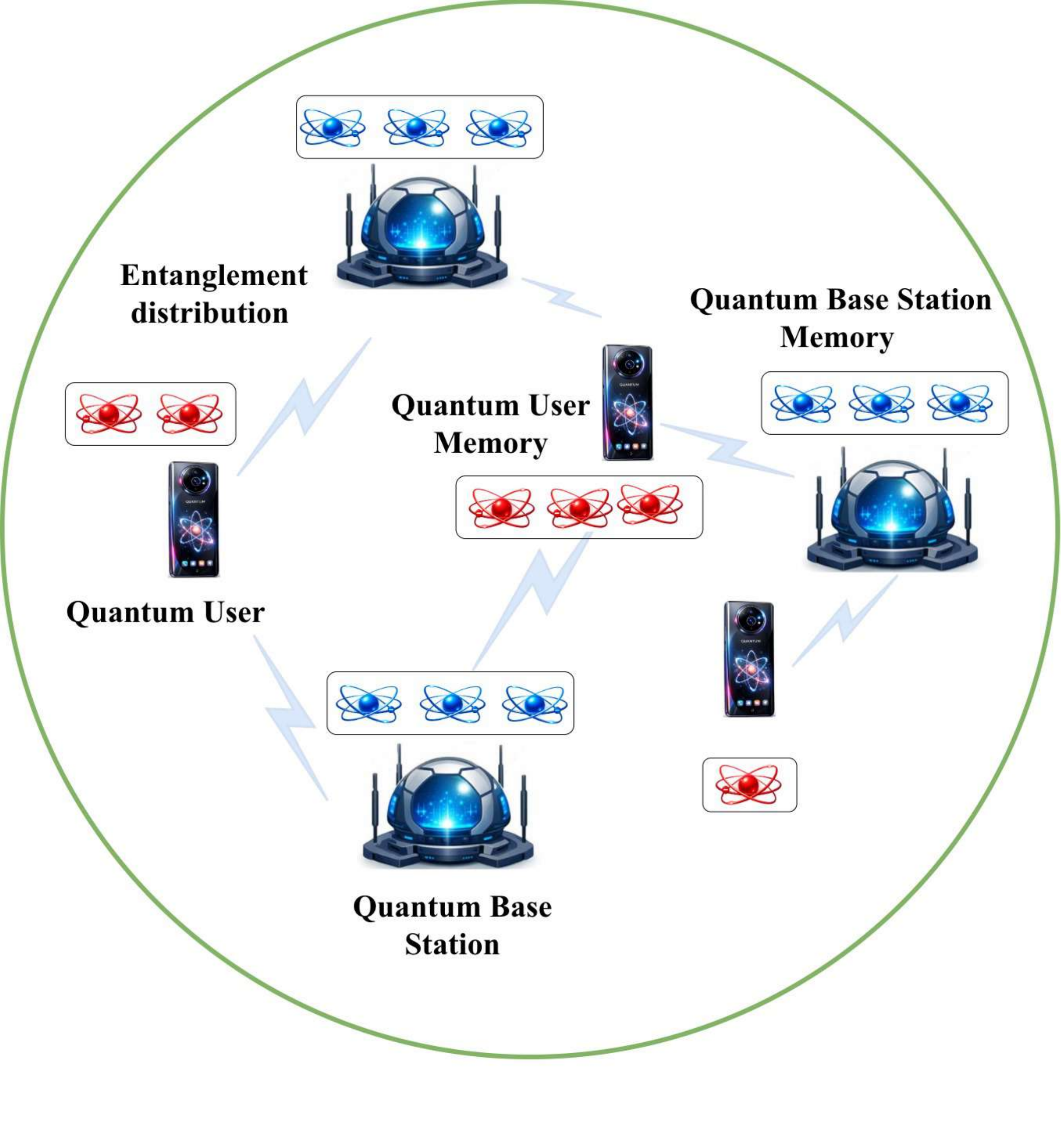}
        \caption{Illustration of the considered multi-connected wireless quantum network and the entanglement purification process between a QBS and a QU.}
        \label{fig:system model}
    \end{figure}
    We consider a multi-connectivity-enabled wireless quantum network, as illustrated in Fig.~\ref{fig:system model}, consisting of a set of QBSs $\mathcal{N}=\{1,2,\ldots,N\}$ and a set of QUs $\mathcal{U}=\{1,2,\ldots,U\}$. The QUs are heterogeneous and support different quantum applications: each QU $j$ has a minimum delivered entanglement-rate requirement $R_j^{{{\min}}}$ and a minimum fidelity requirement $F_j^{{{\min}}}$. Each QBS $n$ generates entangled qubit pairs with a maximum generation capacity of $R_n^{\max}$ pairs/s, which bounds the total rate it can allocate across its associated QUs. One qubit of each pair is stored in the local quantum memory of the QBS, while the other is transmitted to the corresponding QU over an FSO channel. All QBSs and QUs are equipped with quantum memories, with capacities $M_{n,\mathrm{qbs}}^{\max}$ and $M_{j,\mathrm{qu}}^{\max}$ qubits for QBS $n$ and QU $j$, respectively, and with the local gates, measurements, and classical links required for entanglement purification. In the considered multi-connectivity architecture, each QU can be associated with at most $N^{\max}$ QBSs, and the number of associations actually used by a QU is determined by its requirements and the available resources.

    We assume that all QBSs belong to a single operator and are connected through a quantum backbone whose capacity and swapping operations do not limit access-network allocation. Therefore, entanglement delivered to a QU by different QBSs can be aggregated for satisfying its rate requirement, and $F_j^{{{\min}}}$ represents the fidelity requirement of the access segment. Raw-pair quality varies across QBS--QU links due to source imperfections and channel noise. We consider a quasi-static network with fixed channel statistics and user requirements, and evaluate average entanglement rates and memory occupancies.
%- 
\vspace{-2mm}
\subsection{Channel Model}\label{sec:fso_channel_model}
%-
     Each QBS-QU link comprises two channels: (1) an FSO quantum channel for transmitting one qubit of each entangled pair from the QBS to the QU, while the other qubit is retained at the QBS, and (2) a classical channel for control and coordination. The classical channel is used to coordinate connection establishment, communicate heralding information, exchange purification measurement outcomes, and manage resources, particularly quantum memory. We assume that the classical channel is error-free with latency determined by the propagation delay, and therefore only the FSO propagation channel is explicitly modeled in this subsection.

    The FSO channel gain between QBS~$n$ and QU~$j$ is modeled as $g_{n,j}=\mathcal{R}g_{n,j}^{l}g_{n,j}^{p}g_{n,j}^{f}$, where $g_{n,j}^{l}$ represents atmospheric attenuation, $g_{n,j}^{p}$ accounts for geometric collection loss and pointing error, and $g_{n,j}^{f}$ denotes turbulence-induced fading \cite{jamali2016link,farid2007outage}. Atmospheric loss is the attenuation of optical power caused by absorption and scattering due to atmospheric gases and weather phenomena, including fog \cite{8601267}. For a fixed weather condition, it is modeled deterministically as $g_{n,j}^{l}=10^{-\kappa d_{n,j}/10}$, where $\kappa$ denotes the weather-dependent attenuation coefficient and $d_{n,j}$ is the distance of the FSO link between QBS~$n$ and QU~$j$ \cite{jamali2016link}.

    Pointing error refers to the misalignment between the optical beam and the receiver aperture, resulting in a reduction in the collected optical power. Assuming a circular detection aperture, a Gaussian beam, and independent zero-mean Gaussian pointing displacements along the two transverse axes, each with variance $(\sigma_s^2)_{n,j}$, the radial displacement is Rayleigh distributed. Under the approximate aperture-coupling model in \cite{farid2007outage}, the probability density function (PDF) of $g_{n,j}^{p}$ is:
    \begin{equation}
    \label{eq:7}
    f_{g_{n,j}^{p}}\!\left(g_{n,j}^{p}\right)
    =
    \frac{\gamma_{n,j}^{2}}
    {A_{n,j}^{\gamma_{n,j}^{2}}}
    \left(g_{n,j}^{p}\right)^{\gamma_{n,j}^{2}-1},
    \quad 0<g_{n,j}^{p}\leq A_{n,j},
    \end{equation}
    and is zero otherwise. Here, $A_{n,j}=[\mathrm{erf}(v_{n,j})]^2$ approximates the fraction of optical power collected under perfect alignment, and $v_{n,j}=\frac{\sqrt{\pi}\,a}{\sqrt{2}\,w_{n,j}}$ is a dimensionless aperture-to-beam-size parameter, where $a$ is the circular aperture radius, $w_{n,j}$ is the Gaussian beam radius at the $1/e^2$ intensity level, and $\mathrm{erf}(\cdot)$ denotes the error function. We assume that all receivers have the same $a$ and use the far-field approximation $w_{n,j}\simeq\theta_d d_{n,j}$, where $\theta_d$ is the beam-divergence half-angle. Moreover, $\gamma_{n,j}=\frac{(w_{\mathrm{eq}})_{n,j}}{2(\sigma_s)_{n,j}}$, in which $(\sigma_s)_{n,j}\simeq d_{n,j}\sigma_\theta$ and $\sigma_\theta$ denotes the angular pointing-jitter standard deviation. The equivalent beam radius satisfies:
    \vspace{-2mm}
    \begin{equation}
    (w_{\mathrm{eq}})_{n,j}^{2}
    =
    w_{n,j}^{2}
    \frac{\sqrt{\pi}\,\mathrm{erf}(v_{n,j})}
    {2v_{n,j}\exp(-v_{n,j}^{2})}.
    \end{equation}

    Atmospheric turbulence in FSO channels refers to random refractive-index fluctuations in the atmosphere. The resulting normalized irradiance fluctuations are modeled using the Gamma-Gamma distribution, with $\mathbb{E}[g_{n,j}^{f}]=1$. The PDF of $g_{n,j}^{f}$ is given by \cite{8601267,6786381}:
    \begin{equation}
    \label{eq:9}
    \begin{aligned}
    f_{g^{f}_{n,j}}\!\left(g^{f}_{n,j}\right)
     =
    \frac{
    2(\alpha_{n,j}\beta_{n,j})^{
    \frac{\alpha_{n,j}+\beta_{n,j}}{2}}
    }{
    \Gamma(\alpha_{n,j})\Gamma(\beta_{n,j})
    }
    \left(g^{f}_{n,j}\right)^{
    \frac{\alpha_{n,j}+\beta_{n,j}}{2}-1}
    \\
     \times
    K_{\alpha_{n,j}-\beta_{n,j}}
    \!\left(
    2\sqrt{\alpha_{n,j}\beta_{n,j}g^{f}_{n,j}}
    \right),
     \quad g^{f}_{n,j}>0,
    \end{aligned}
    \end{equation}
    where $\Gamma(\cdot)$ denotes the Gamma function and $K_{\nu}(\cdot)$ denotes the $\nu$th-order modified Bessel function of the second kind. The parameters $\alpha_{n,j}$ and $\beta_{n,j}$ represent the effective numbers of large-scale and small-scale turbulence cells, respectively. Under the plane-wave approximation, with aperture averaging neglected, these parameters are expressed as \cite{8601267}:
    \begin{align}
    \label{eq:10}
    \alpha_{n,j}
    &=
    \left[
    \exp\!\left(
    \frac{0.49(\sigma_R^2)_{n,j}}
    {\left(1+1.11(\sigma_R)_{n,j}^{12/5}\right)^{7/6}}
    \right)-1
    \right]^{-1},
    \\
    \beta_{n,j}
    &=
    \left[
    \exp\!\left(
    \frac{0.51(\sigma_R^2)_{n,j}}
    {\left(1+0.69(\sigma_R)_{n,j}^{12/5}\right)^{5/6}}
    \right)-1
    \right]^{-1},
    \end{align}
    where $(\sigma_R^2)_{n,j}=1.23\,C_n^2 k^{7/6}d_{n,j}^{11/6}$ is the Rytov variance \cite{al2001mathematical}, which quantifies the turbulence strength of the FSO link between QBS~$n$ and QU~$j$, and $(\sigma_R)_{n,j}=\sqrt{(\sigma_R^2)_{n,j}}$. Here, $C_n^2$ is the refractive-index structure parameter, assumed constant along the propagation path, $k=2\pi/\lambda_{\mathrm{FSO}}$ is the optical wave number, and $\lambda_{\mathrm{FSO}}$ is the optical wavelength. 
%-
 \subsection{Entanglement Generation and Distribution} \label{sec:EGR}
%-
     In the considered FSO-based quantum network, each QBS generates entangled qubit pairs for its associated QUs. Owing to imperfections in the entanglement generation process, the generated pairs generally deviate from ideal Bell states. For analytical tractability, we consider states obtained through bilateral Pauli twirling, which removes off-diagonal terms in the Bell basis while preserving the Bell-state populations. The resulting two-qubit state is represented by the following Bell-diagonal density matrix:
    \begin{equation*}
    \rho_{n,j}
    =
    (\lambda_{n,j})_{\mathrm{A}}\boldsymbol{\Phi}_{\mathrm{A}}
    +
    (\lambda_{n,j})_{\mathrm{B}}\boldsymbol{\Phi}_{\mathrm{B}}
    +
    (\lambda_{n,j})_{\mathrm{C}}\boldsymbol{\Phi}_{\mathrm{C}}
    +
    (\lambda_{n,j})_{\mathrm{D}}\boldsymbol{\Phi}_{\mathrm{D}},
    \end{equation*}
    where
    $\boldsymbol{\Phi}_{\mathrm{A}}
    =|\Phi^{+}\rangle\langle\Phi^{+}|$,
    $\boldsymbol{\Phi}_{\mathrm{B}}
    =|\Phi^{-}\rangle\langle\Phi^{-}|$,
    $\boldsymbol{\Phi}_{\mathrm{C}}
    =|\Psi^{+}\rangle\langle\Psi^{+}|$, and
    $\boldsymbol{\Phi}_{\mathrm{D}}
    =|\Psi^{-}\rangle\langle\Psi^{-}|$
    denote the density matrices of the four Bell states.
    The corresponding probability coefficients satisfy
    $\sum_{\zeta\in\{\mathrm{A},\mathrm{B},\mathrm{C},\mathrm{D}\}}
    (\lambda_{n,j})_{\zeta}=1$ and
    $(\lambda_{n,j})_{\zeta}\geq 0$.
    The four Bell states are defined as: 
    $
    |\Phi^{\pm}\rangle
     =
    \frac{1}{\sqrt{2}}\left(|00\rangle\pm|11\rangle\right)$ and $ 
    |\Psi^{\pm}\rangle      =
    \frac{1}{\sqrt{2}}\left(|01\rangle\pm|10\rangle\right)$. 
    
    The first qubit is a matter qubit stored at the QBS, and the second is a flying photonic qubit transmitted to the corresponding QU over the FSO channel. The fidelity of the generated Bell-diagonal state $\rho_{n,j}$ with respect to the target Bell state $|\Phi^{+}\rangle$ is:
    \begin{equation}
    F_{n,j}
    =
    \langle\Phi^{+}|\rho_{n,j}|\Phi^{+}\rangle
    =
    (\lambda_{n,j})_{\mathrm{A}}.
    \label{initial fidelity}
    \end{equation}
    
    During storage, the matter qubit is subject to memory decoherence, while during transmission, the flying qubit experiences optical loss and may undergo state errors. The FSO propagation effects in Section \ref{sec:fso_channel_model} determine photon delivery, whereas memory decoherence and state errors determine the fidelity of the shared pair conditioned on successful delivery.  These effects are characterized in the following subsections. 
%-    
 \subsubsection{EGR and EDR}\label{subsec:egr_edr}
%-
    The entanglement generation rate (EGR) allocated by QBS~$n$ to QU~$j$ is denoted by $r_{n,j}$ and measured in pairs/s. For each generated pair, the QBS retains one qubit and transmits the other to the corresponding QU. Due to FSO channel impairments, the rate of successfully distributed pairs is generally lower than the EGR.    
    Following the threshold-based model in \cite{chehimi2025reconfigurable}, we approximate successful delivery by the event that the channel gain exceeds a predefined threshold $\eta_{\mathrm{th}}$. The resulting effective delivery-success probability is $s_{n,j}=\Pr(g_{n,j}\geq\eta_{\mathrm{th}})$. This probability accounts for atmospheric attenuation, pointing errors, and atmospheric turbulence through the FSO channel model in Section~\ref{sec:fso_channel_model}. This on-off abstraction treats links whose gain exceeds $\eta_{\mathrm{th}}$ as successful, while enabling tractable link-level characterization within the network-level optimization. Using the Meijer $G$-function, the probability is expressed as \cite{chehimi2025reconfigurable}:
    \begin{equation}
    \label{eq:success_prob}
    \begin{aligned}
    s_{n,j}
    &=1-
    \frac{\gamma_{n,j}^{2}}
    {\Gamma(\alpha_{n,j})\Gamma(\beta_{n,j})}
    \\
    &\quad\times
    G^{3,1}_{2,4}\!\left(
    \frac{\alpha_{n,j}\beta_{n,j}\eta_{\mathrm{th}}}
    {\mathcal{R}A_{n,j}g^{l}_{n,j}}
    \;\middle|\;
    \begin{array}{c}
    1,\,\gamma_{n,j}^{2}+1\\
    \gamma_{n,j}^{2},\,\alpha_{n,j},\,\beta_{n,j},\,0
    \end{array}
    \right).
    \end{aligned}
    \end{equation}

    Let the binary variable $x_{n,j}$ indicate QBS-QU association, with $x_{n,j}=1$ if QU~$j$ is associated with QBS~$n$ and $x_{n,j}=0$ otherwise. For a fixed generation-rate allocation, the average entanglement distribution rate (EDR) from QBS~$n$ to QU~$j$ before purification is therefore:
    \begin{equation}
    R_{n,j}=x_{n,j}r_{n,j}s_{n,j}.
    \end{equation} 
     
%-    
\subsubsection{Fidelity of the Received State} \label{fid}
%-
    Memory decoherence and transmission-induced state errors can reduce the fidelity of the generated entangled state from its initial value in \eqref{initial fidelity}. We therefore determine the state shared between QBS~$n$ and QU~$j$, conditioned on successful photon reception, and evaluate its fidelity. Optical loss is accounted for through the delivery-success probability, while the conditional state evolution is described below.

    First, we consider the decoherence experienced by the matter qubit while the flying qubit is being transmitted. Memory decoherence is modeled using a dephasing channel, which acts on a single-qubit density matrix $\rho$ as:
    \begin{equation}
      \rho \mapsto (1-p)\rho+pZ\rho Z , 
    \end{equation} where $Z$ is the Pauli-$Z$ operator and $p$ is the phase-flip probability. Since the first qubit of $\rho_{n,j}$ is the matter qubit, its state evolution is described by $\rho'_{n,j}
    =\mathcal{C}_1(\rho_{n,j})=\left(1-(p_1)_{n,j}\right)\rho_{n,j} +(p_1)_{n,j}(Z\otimes I)
    \rho_{n,j}(Z\otimes I)$, where $I$ is the single-qubit identity operator and
    \begin{equation}
    (p_1)_{n,j}
    =
    \frac{1}{2}\left(1-e^{-t_{n,j}/T_s}\right).
    \end{equation}
    Here, $T_s$ is the coherence time of the QBS memory, assumed identical across all QBS memory units. For the state evaluated at photon reception, including the modeled processing delay, the storage duration is $t_{n,j}=d_{n,j}/c+T_{\mathrm p}$, where $c$ is the speed of light and $T_{\mathrm p}$ is the processing delay \cite{chehimi2025reconfigurable}. This duration does not include subsequent waiting for a classical acknowledgment.
    Next, conditioned on successful photon reception, we model residual errors affecting the flying qubit using a symmetric depolarizing channel. For a single-qubit density matrix $\rho$, this channel is:
    \begin{equation}
    \rho \mapsto (1-p)\rho
    +\frac{p}{3}\left(X\rho X+Y\rho Y+Z\rho Z\right),
    \label{depolarizing channel}
    \end{equation}
    where $X$, $Y$, and $Z$ are the Pauli operators. The parameter $p$ denotes the total probability of a non-identity Pauli error, with each of the three errors occurring with probability $p/3$. For link $(n,j)$, this probability is denoted by $(p_2)_{n,j}$. We treat it as a known link parameter that can be estimated through channel characterization.

    Applying this channel to the second qubit of $\rho'_{n,j}$ yields:
    \begin{equation}
    \begin{aligned}
    \rho''_{n,j}
    &=\mathcal{C}_2(\rho'_{n,j})=\left(1-(p_2)_{n,j}\right)\rho'_{n,j}\\
    &\quad+\frac{(p_2)_{n,j}}{3}
    \sum_{V\in\{X,Y,Z\}}
    (I\otimes V)\rho'_{n,j}(I\otimes V).
    \end{aligned}
    \label{depolarizing on flying}
    \end{equation}
    Memory dephasing of the matter qubit and depolarizing errors on the flying qubit are assumed to occur independently.

    \begin{lemma}
    For an initial Bell-diagonal state $\rho_{n,j}$, under independent memory dephasing on the matter qubit and symmetric depolarizing noise on the flying qubit, the resulting shared state $\rho''_{n,j}=\mathcal C_2(\mathcal C_1(\rho_{n,j}))$, conditional on successful photon reception, remains Bell diagonal and is given by:
    \begin{equation}
    \begin{aligned}
    \rho''_{n,j}
    ={} 
    (\lambda''_{n,j})_{\mathrm A}\boldsymbol{\Phi}_{\mathrm A}
    +
    (\lambda''_{n,j})_{\mathrm B}\boldsymbol{\Phi}_{\mathrm B} +
    (\lambda''_{n,j})_{\mathrm C}\boldsymbol{\Phi}_{\mathrm C}
    +
    (\lambda''_{n,j})_{\mathrm D}\boldsymbol{\Phi}_{\mathrm D},
    \end{aligned}
    \label{final state}
    \end{equation}
    where, for
    $\alpha\in\{\mathrm A,\mathrm B,\mathrm C,\mathrm D\}$,
    \[
    \begin{aligned}
    (\lambda''_{n,j})_{\alpha}
    ={} 
    \left(1-(p_2)_{n,j}\right)
    (\lambda'_{n,j})_{\alpha} +
    \frac{(p_2)_{n,j}}{3}\!\!\!\!
    \sum_{\substack{
    \beta\in\{\mathrm A,\mathrm B,\mathrm C,\mathrm D\}\\
    \beta\neq\alpha}}
    (\lambda'_{n,j})_{\beta},
    \end{aligned}
    \]
    and
    $
    \begin{aligned}
    (\lambda'_{n,j})_{\alpha}
    ={}&
    \left(1-(p_1)_{n,j}\right)
    (\lambda_{n,j})_{\alpha}+
    (p_1)_{n,j}(\lambda_{n,j})_{\beta},
    \end{aligned}
    $
    with $(\alpha,\beta)\in
    \{(\mathrm A,\mathrm B),(\mathrm B,\mathrm A),
      (\mathrm C,\mathrm D),(\mathrm D,\mathrm C)\}$.
    \end{lemma}
    
    \begin{proof}
    See Appendix \ref{appendix-a}.
    \end{proof}
    
    The fidelity of the resulting shared state with respect to $|\Phi^+\rangle$ is therefore:
    \begin{equation}
    F''_{n,j}
    =
    \langle\Phi^+|\rho''_{n,j}|\Phi^+\rangle
    =
    (\lambda''_{n,j})_{\mathrm A}.
    \end{equation}
%- 
\subsection{Entanglement Purification Protocol} \label{sec4} 
%-   
    In this section, we characterize entanglement purification using the DEJMPS protocol~\cite{deutsch1996quantum}, which operates on the Bell-diagonal states considered in our model. The initial shared state for purification on link $(n,j)$ is $\rho''_{n,j}$ in \eqref{final state}, with fidelity $F''_{n,j}$.  We assume that the pairs supplied to purification on a given link are independent copies of this state, with identical modeled channel-error parameters and memory-storage durations.    
    In the considered framework, we restrict entanglement distribution to links with $F''_{n,j}>0.5$, such that the target Bell component $\Phi^+$ is dominant and satisfies the standard distillability condition for Bell-diagonal states; operational imperfections and memory decoherence can impose stricter conditions. Links with $F''_{n,j}\leq 0.5$ are excluded. For an eligible link, if $F''_{n,j}$ already satisfies the fidelity requirement of QU~$j$, no purification is needed. Otherwise, purification is attempted, and the link is considered usable only if the resulting fidelity satisfies the requirement under the modeled constraints.
    
    For a single round, consider two entangled pairs, $(S_1,U_1)$ and $(S_2,U_2)$, shared between QBS~$n$ and QU~$j$. The qubits $S_1$ and $S_2$ are stored at the QBS, while $U_1$ and $U_2$ are stored at the QU. Following the local single-qubit rotations prescribed by DEJMPS, the nodes apply bilateral CNOT operations, $\mathrm{CNOT}_{S_1\rightarrow S_2}$ and $\mathrm{CNOT}_{U_1\rightarrow U_2}$. They then measure the target qubits $S_2$ and $U_2$ in the computational basis and exchange the outcomes over the classical channel. If the outcomes agree, the control pair $(S_1,U_1)$ is retained; otherwise, it is discarded. The expected pair yield, derived later in this section, measures the average number of retained output pairs per input pair, accounting for the two pairs consumed by each purification attempt and its probability of success.
%-
\subsubsection{DEJMPS Protocol}
%-
    The DEJMPS protocol operates on Bell-diagonal states without requiring the Werner form. For each QBS-QU link, we use two independent copies of $\rho^0_{n,j}=\rho''_{n,j}$ defined in \eqref{final state}. The input state may differ across links. Specifically,
    \begin{equation}
    \rho^0_{n,j}
    =
    (\lambda^0_{n,j})_{\mathrm A}\boldsymbol{\Phi}_{\mathrm A}
    +
    (\lambda^0_{n,j})_{\mathrm B}\boldsymbol{\Phi}_{\mathrm B}
    +
    (\lambda^0_{n,j})_{\mathrm C}\boldsymbol{\Phi}_{\mathrm C}
    +
    (\lambda^0_{n,j})_{\mathrm D}\boldsymbol{\Phi}_{\mathrm D},
    \label{eq18}
    \end{equation}
    where $(\lambda^0_{n,j})_{\alpha} =(\lambda''_{n,j})_{\alpha}$ for $\alpha\in\{\mathrm A,\mathrm B,\mathrm C,\mathrm D\}$.
    
    We first characterize a purification round with ideal local gates and measurements, before accounting for additional memory decoherence. Using the DEJMPS rotations $R_x(\pi/2)$ at the QBS and $R_x(-\pi/2)$ at the QU on both input pairs, where $R_x(\theta)=\exp(-i\theta X/2)$, followed by bilateral CNOT operations and coincident computational-basis measurement outcomes, the retained pair coefficients are given by:
    \begin{equation}
    (\lambda^1_{n,j})_{\zeta}
    =
    \frac{1}{p_{\mathrm{pur},n,j}^{1}}
    \begin{cases}
    \left((\lambda^0_{n,j})_{\alpha}\right)^2
    +
    \left((\lambda^0_{n,j})_{\beta}\right)^2,
    & \zeta\in\{\mathrm A,\mathrm C\},\\[1mm]
    2(\lambda^0_{n,j})_{\alpha}
    (\lambda^0_{n,j})_{\beta},
    & \zeta\in\{\mathrm B,\mathrm D\},
    \end{cases}
    \label{eq:dejmps-coefficients}
    \end{equation}
    where the input indices are defined by:
    \[
    (\alpha,\beta)=
    \begin{cases}
    (\mathrm A,\mathrm D),
    & \zeta\in\{\mathrm A,\mathrm B\},\\
    (\mathrm B,\mathrm C),
    & \zeta\in\{\mathrm C,\mathrm D\},
    \end{cases}
    \]
    and 
    \begin{equation}
    \begin{aligned}
    p_{\mathrm{pur},n,j}^{1}
    ={}&
    \left(
    (\lambda^0_{n,j})_{\mathrm A}
    +
    (\lambda^0_{n,j})_{\mathrm D}
    \right)^2 +
    \left(
    (\lambda^0_{n,j})_{\mathrm B}
    +
    (\lambda^0_{n,j})_{\mathrm C}
    \right)^2
    \end{aligned}
    \end{equation}
    is the probability of success of the purification round. Conditional on success, the retained state is:
    \begin{equation}
    \begin{aligned}
    \rho^1_{n,j}
    ={}&
    (\lambda^1_{n,j})_{\mathrm A}\boldsymbol{\Phi}_{\mathrm A}
    +
    (\lambda^1_{n,j})_{\mathrm B}\boldsymbol{\Phi}_{\mathrm B} +
    (\lambda^1_{n,j})_{\mathrm C}\boldsymbol{\Phi}_{\mathrm C}
    +
    (\lambda^1_{n,j})_{\mathrm D}\boldsymbol{\Phi}_{\mathrm D}.
    \end{aligned}
    \label{state before dephasing}
    \end{equation}
%-
\subsubsection{Memory Decoherence} \label{deco}
%-
    Following the local operations and measurements in each purification round, the surviving pair remains stored in the quantum memories of the QBS and the QU while the nodes exchange their measurement outcomes. During this waiting period, both qubits undergo memory decoherence, which can reduce the fidelity of the purified pair.
    
    We model this decoherence using independent dephasing channels acting on the two qubits. We consider simultaneous exchange of the measurement outcomes over a direct classical link and neglect local operation, measurement, and processing durations. The storage interval considered here is therefore $\tau_{n,j}=d_{n,j}/c$. The corresponding dephasing probabilities are:
    \[
    \begin{aligned}
    (p_3)_{n,j}
    =
    \frac{1}{2}
    \left(1-e^{-\tau_{n,j}/T_{\mathrm{s}}}\right),\\\quad
    (p_4)_{n,j}
    =
    \frac{1}{2}
    \left(1-e^{-\tau_{n,j}/T_{\mathrm{u}}}\right),
    \end{aligned}
    \]
    where $T_{\mathrm{s}}$ and $T_{\mathrm{u}}$ denote the dephasing coherence times of the QBS and QU memories, respectively. All QBS memories are assumed to have the same $T_{\mathrm{s}}$, and all QU memories are assumed to have the same $T_{\mathrm{u}}$.
    
    \begin{lemma}
    Conditioned on a successful purification round, applying independent dephasing channels to both qubits of $\rho^1_{n,j}$ yields:
    \begin{equation}
    \begin{aligned}
    \tilde{\rho}^1_{n,j}
    ={}&\mathcal{C}_3(\rho^1_{n,j})=
    \left(1-(p_3)_{n,j}\right)
    \left(1-(p_4)_{n,j}\right)\rho^1_{n,j}\\
    &+
    (p_3)_{n,j}\left(1-(p_4)_{n,j}\right)
    (Z\otimes I)\rho^1_{n,j}(Z\otimes I)\\
    &+
    \left(1-(p_3)_{n,j}\right)(p_4)_{n,j}
    (I\otimes Z)\rho^1_{n,j}(I\otimes Z)\\
    &+
    (p_3)_{n,j}(p_4)_{n,j}
    (Z\otimes Z)\rho^1_{n,j}(Z\otimes Z).
    \end{aligned}
    \label{eq:C3-channel}
    \end{equation}
    The resulting state remains Bell diagonal and is written as:
    \begin{equation}
    \begin{aligned}
    \tilde{\rho}^1_{n,j}
    ={}&
    (\tilde{\lambda}^1_{n,j})_{\mathrm A}
    \boldsymbol{\Phi}_{\mathrm A}
    +
    (\tilde{\lambda}^1_{n,j})_{\mathrm B}
    \boldsymbol{\Phi}_{\mathrm B}+
    (\tilde{\lambda}^1_{n,j})_{\mathrm C}
    \boldsymbol{\Phi}_{\mathrm C}
    +
    (\tilde{\lambda}^1_{n,j})_{\mathrm D}
    \boldsymbol{\Phi}_{\mathrm D},
    \end{aligned}
    \label{eq:state-after-memory-decoherence}
    \end{equation}
   where
\begin{equation}
    (\tilde{\lambda}^{1}_{n,j})_{\alpha}
    =
    (q_0)_{n,j}(\lambda^{1}_{n,j})_{\alpha}
    +
    (q_1)_{n,j}(\lambda^{1}_{n,j})_{\beta},
\end{equation}
for
$(\alpha,\beta)\in
\{(\mathrm A,\mathrm B),(\mathrm B,\mathrm A),
(\mathrm C,\mathrm D),(\mathrm D,\mathrm C)\}$,
with
\begin{equation}
    \begin{aligned}
    (q_0)_{n,j}
    &=
    \left(1-(p_3)_{n,j}\right)
    \left(1-(p_4)_{n,j}\right)+
    (p_3)_{n,j}(p_4)_{n,j},
    \end{aligned}
\end{equation}
and
\begin{equation}
    \begin{aligned}
    (q_1)_{n,j}
    &=
    (p_3)_{n,j}\left(1-(p_4)_{n,j}\right)+
    \left(1-(p_3)_{n,j}\right)(p_4)_{n,j}.
    \end{aligned}
\end{equation}
    \end{lemma}
    
    \begin{proof}
    See Appendix \ref{appendix-b}.
    \end{proof}
    
    The fidelity after purification and the subsequent storage interval is:
    \begin{equation}
    F^1_{n,j}
    =
    \langle\Phi^+|\tilde{\rho}^1_{n,j}|\Phi^+\rangle
    =
    (\tilde{\lambda}^1_{n,j})_{\mathrm A}.
    \end{equation}
    If another purification round is required, $\tilde{\rho}^1_{n,j}$ describes its input pairs, assuming that two independent copies are available and that additional waiting for a partner pair is neglected.
%-
\subsubsection{Multi-round Purification}
%-
    Multiple purification rounds may be required to satisfy a QU's minimum fidelity requirement. After each successful round and the subsequent storage interval, the fidelity is evaluated, and an additional round is considered if the fidelity remains below the minimum requirement. Since the initial states and fidelity requirements may differ across QBS-QU links, the required number of purification rounds can also vary across links.
    Let $k$ denote the purification round index. The recursion is initialized as
    $
    \tilde{\rho}^{0}_{n,j}=\rho''_{n,j} $, $
    (\tilde{\lambda}^{0}_{n,j})_{\alpha}
    =(\lambda''_{n,j})_{\alpha}$ for $\alpha\in\{\mathrm A,\mathrm B,\mathrm C,\mathrm D\}$, with $F^0_{n,j}=F''_{n,j}$. Each round operates on two independent copies of $\tilde{\rho}^{k-1}_{n,j}$. We assume constant classical communication latency and memory coherence times across rounds, neglecting partner-pair waiting.
    
    Assuming a successful purification in round $k$, the Bell-state coefficients before the subsequent memory decoherence are:
    \begin{equation}
    (\lambda^k_{n,j})_{\zeta}
    =
    \frac{1}{p_{\mathrm{pur},n,j}^{k}}
    \begin{cases}
    \left((\tilde{\lambda}^{k-1}_{n,j})_{\alpha}\right)^2
    +
    \left((\tilde{\lambda}^{k-1}_{n,j})_{\beta}\right)^2,
      \zeta\in\{\mathrm A,\mathrm C\},\\
    2(\tilde{\lambda}^{k-1}_{n,j})_{\alpha}
    (\tilde{\lambda}^{k-1}_{n,j})_{\beta},
     ~~~~~~~~~~~~ \zeta\in\{\mathrm B,\mathrm D\},
    \end{cases}
    \label{eq:dejmps-coefficients-k}
    \end{equation}
    where
    \[
    (\alpha,\beta)=
    \begin{cases}
    (\mathrm A,\mathrm D),
    & \zeta\in\{\mathrm A,\mathrm B\},\\
    (\mathrm B,\mathrm C),
    & \zeta\in\{\mathrm C,\mathrm D\},
    \end{cases}
    \]
    in which the success probability of round $k$ is:
    \begin{equation}
    \begin{aligned}
    p_{\mathrm{pur},n,j}^{k}
    &=
    \left(
    (\tilde{\lambda}^{k-1}_{n,j})_{\mathrm A}
    +
    (\tilde{\lambda}^{k-1}_{n,j})_{\mathrm D}
    \right)^2 +
    \left(
    (\tilde{\lambda}^{k-1}_{n,j})_{\mathrm B}
    +
    (\tilde{\lambda}^{k-1}_{n,j})_{\mathrm C}
    \right)^2.
    \end{aligned}
    \label{eq:purification-success-k}
    \end{equation}
    
    After accounting for memory decoherence during the classical communication interval, the coefficients become:
    \begin{equation}
    (\tilde{\lambda}^k_{n,j})_{\alpha}
    =
    (q_0)_{n,j}(\lambda^k_{n,j})_{\alpha}
    +
    (q_1)_{n,j}(\lambda^k_{n,j})_{\beta},
    \label{eq:dephasing-coefficients-k}
    \end{equation}
    where $(\alpha,\beta)\in \{(\mathrm A,\mathrm B),(\mathrm B,\mathrm A),   (\mathrm C,\mathrm D),(\mathrm D,\mathrm C)\}$. 

\begin{figure}[t]
    \centering
    \subfloat[Satisfied fidelity requirement within $K^{\max}$ rounds.]{%
        \includegraphics[width=\columnwidth]{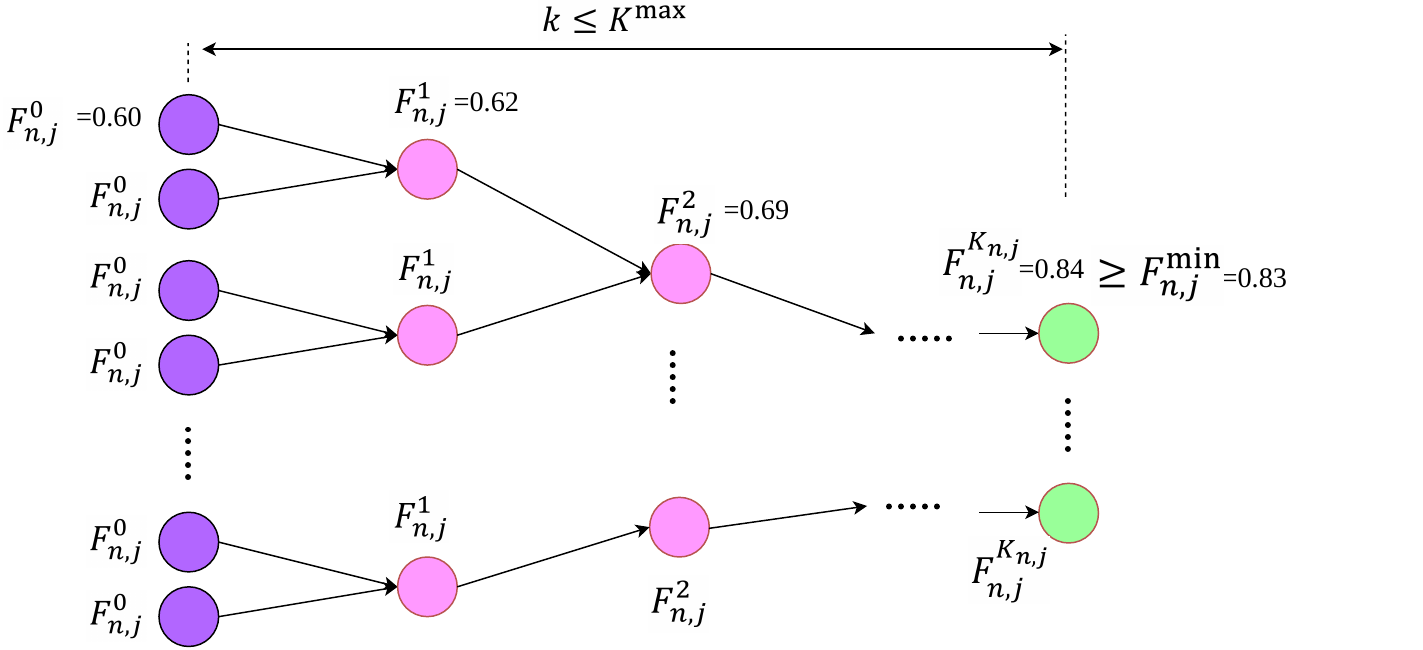}%
        \label{fig:satisfied}}
    
    \vspace{2mm}
    
    \subfloat[Unsatisfied fidelity requirement within $K^{\max}$ rounds.]{%
        \includegraphics[width=0.84\columnwidth]{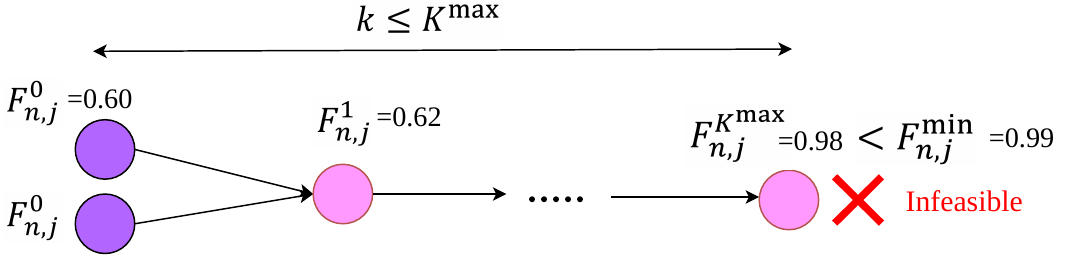}%
        \label{fig:unsatisfied}}
    \caption{Multi-round entanglement purification within the maximum allowed number of rounds $K^{\max}=6$. Illustrative fidelity values correspond to ideal DEJMPS rounds on a Bell-diagonal input state with $F^0_{n,j}=0.60$.}
    \label{fidfid}
    \end{figure}

    Also, $(q_0)_{n,j}$ and $(q_1)_{n,j}$ are defined in Section~\ref{deco}. The resulting state and its fidelity are:
 \begin{equation}
    \begin{gathered}
    \tilde{\rho}^k_{n,j}
    =
    (\tilde{\lambda}^k_{n,j})_{\mathrm A}
    \boldsymbol{\Phi}_{\mathrm A}
    +
    (\tilde{\lambda}^k_{n,j})_{\mathrm B}
    \boldsymbol{\Phi}_{\mathrm B}
    +
    (\tilde{\lambda}^k_{n,j})_{\mathrm C}
    \boldsymbol{\Phi}_{\mathrm C}
    +
    (\tilde{\lambda}^k_{n,j})_{\mathrm D}
    \boldsymbol{\Phi}_{\mathrm D},\\
    F^k_{n,j}
    =
    (\tilde{\lambda}^k_{n,j})_{\mathrm A}.
    \end{gathered}
    \label{eq:purification-k}
\end{equation}
    For each eligible link, the minimum required number of purification rounds is:
    \begin{equation}
    K^{{\min}}_{n,j}
    =
    {{\min}}\left\{
    k\in\{0,\ldots,K^{\max}\}:
    F^k_{n,j}\geq F_j^{{{\min}}}
    \right\},
    \label{eq:required-purification-rounds}
    \end{equation}
    where $K^{\max}$ denotes the maximum allowed number of rounds, which is the same for all links. If $F^0_{n,j}\geq F_j^{{{\min}}}$, then $K^{{\min}}_{n,j}=0$, and no purification is required. If no round within the allowed range satisfies the fidelity requirement, the link is excluded from allocation. Fig.~\ref{fidfid} illustrates this process with ideal DEJMPS rounds. In Fig. \ref{fig:satisfied}, a link with $F^0_{n,j}=0.60$ and $F_j^{{{\min}}}=0.83$ reaches $F^{4}_{n,j}=0.84$, so $K^{{\min}}_{n,j}=4$. Each successfully purified output pair requires at least $2^{4}=16$ raw input pairs, which illustrates the rate cost of purification. In Fig. \ref{fig:unsatisfied}, the same input state cannot meet $F_j^{{{\min}}}=0.99$, since the fidelity reaches only $0.98$ after $K^{\max}=6$ rounds. The link is therefore excluded from allocation.

    To characterize the delivered rate, we adopt a steady-state model in which successful output pairs are pooled and paired for the next round, without additional buffering losses. The cumulative purification yield after $k$ rounds is:
    \begin{equation}
    \eta_{n,j}^{(k)}
    =
    \prod_{\ell=1}^{k}
    \frac{p_{\mathrm{pur},n,j}^{\ell}}{2},
    \qquad
    \eta_{n,j}^{(0)}=1.
    \label{eq:p-pur-total}
    \end{equation}
    Each factor accounts for the consumption of two input pairs per attempt and the probability of retaining one output pair. Thus, although purification can improve the fidelity of the retained pairs, the yield decreases with each additional round. Since $ p^{\ell}_{\mathrm{pur},n,j}\leq 1$ , it follows that $\eta^{(k)}_{n,j}\leq 2^{-k}$, i.e., each additional round reduces the delivered rate by at least a factor of two. Accordingly, the final EDR on link $({n,j})$ is:
    \begin{equation}
    D_{n,j}(K_{n,j})
    =
    x_{n,j}r_{n,j}s_{n,j}\eta_{n,j}^{(K_{n,j})}.
    \label{eq:final-edr}
    \end{equation}
    
    We next characterize the average memory occupancy of an active link. Each generated pair occupies one QBS memory slot for the initial storage duration $t_{n,j}$, including unsuccessful distribution attempts. During each purification attempt, the target qubits are measured  and released, while one control qubit at each endpoint remains stored for $\tau_{n,j}$ until the outcome is known. We neglect local operation durations, waiting to obtain a partner pair, and storage after final delivery.
    \begin{proposition}
    Under the stated steady-state storage assumptions, the average memory occupancy at QBS $n$ attributable to an active link $(n,j)$ is:
    \begin{equation}
    m_{n,j}^{n}
    =
    r_{n,j}t_{n,j}
    +
    \frac{r_{n,j}s_{n,j}\tau_{n,j}}{2}
    \sum_{\ell=0}^{K_{n,j}-1}
    \eta_{n,j}^{(\ell)}.
    \label{tag22}
    \end{equation}
    The corresponding average memory occupancy at QU $j$ is:
    \begin{equation}
    m_{n,j}^{j}
    =
    \frac{r_{n,j}s_{n,j}\tau_{n,j}}{2}
    \sum_{\ell=0}^{K_{n,j}-1}
    \eta_{n,j}^{(\ell)}.
    \label{tag23}
    \end{equation}
    For $K_{n,j}=0$, the sums are interpreted as zero.
    \end{proposition}
    
    \begin{proof}
    See Appendix \ref{appendix-d}.
    \end{proof}
%-
\section{Problem Formulation and Solution Method}\label{sec:3}
%-
    We maximize the total delivered entanglement rate of the considered multi-connected wireless quantum network by jointly optimizing the generation-rate allocation $r_{n,j}$, QBS-QU association $x_{n,j}$, and number of purification rounds $K_{n,j}$. The problem is formulated as:
    \begin{equation}
    \begin{aligned}
    \max_{\{x_{n,j},r_{n,j},K_{n,j}\}} &\quad \sum_{n\in\mathcal N}\sum_{j\in\mathcal U} D_{n,j}(K_{n,j})\\
    \text{s.t.}\quad
    \mathrm{C1}:& \quad\sum_{n\in\mathcal N}D_{n,j}(K_{n,j}) \geq R_j^{{{\min}}},\quad \forall j,\\
    \mathrm{C2}:& \quad\sum_{j\in\mathcal U}x_{n,j}r_{n,j} \leq R_n^{\max},\quad \forall n,\\
    \mathrm{C3}:& \quad F_{n,j}^{K_{n,j}} \geq x_{n,j}F_j^{{{\min}}},\quad \forall n,j,\\
    \mathrm{C4}:& \quad\sum_{j\in\mathcal U} x_{n,j}m_{n,j}^{n}(K_{n,j}) \leq M_{n,\mathrm{qbs}}^{\max},\quad \forall n,\\
    \mathrm{C5}:& \quad\sum_{n\in\mathcal N} x_{n,j}m_{n,j}^{j}(K_{n,j}) \leq M_{j,\mathrm{qu}}^{\max},\quad \forall j,\\
     \mathrm{C6}:&\quad \sum_{n\in\mathcal N}x_{n,j}    \leq N^{\max},\quad \forall j,\\  
    \mathrm{C7}:& \quad x_{n,j}\in\{0,1\},\quad \forall n,j,\\
    \mathrm{C8}:& \quad r_{n,j}\geq0,\quad \forall n,j,\\
    \mathrm{C9}:& \quad K_{n,j}\in\{0,\ldots,K^{\max}\},\quad \forall n,j.
    \end{aligned}
    \label{35}
    \end{equation}
    Here, constraint~$\mathrm{C1}$ enforces QUs' minimum delivered-rate requirements, while $\mathrm{C2}$ limits each QBS's total generation rate. Constraint~$\mathrm{C3}$ enforces the fidelity requirement on active links. Constraints~$\mathrm{C4}$ and $\mathrm{C5}$ bound the average memory occupancy at the QBSs and QUs, respectively. Constraint~$\mathrm{C6}$ permits each QU to associate with up to $N^{\max}$ QBSs. Finally, $\mathrm{C7}$-$\mathrm{C9}$ specify binary associations, nonnegative generation rates, and nonnegative integer purification rounds.
%-
\subsection{Proposed Solution Method}
%-
    Problem~\eqref{35} is a mixed-integer nonlinear programming (MINLP) problem involving continuous generation rates, binary associations, and integer purification rounds. The discrete decisions and nonlinear coupling make global optimization computationally challenging. We first determine the minimum number of purification rounds for each eligible link and then apply an AO framework to optimize association and generation-rate allocation.
    
    \noindent\textbf{Optimal Number of Purification Rounds:}
    Under the considered model, each link's fidelity sequence and purification success probabilities are independent of the association and generation-rate allocation. Therefore, for each eligible active link, the optimal number of purification rounds is the minimum number satisfying its fidelity requirement, i.e., $K_{n,j}^{\star}=K_{n,j}^{{{\min}}}$, where $K_{n,j}^{{{\min}}}$ is defined in \eqref{eq:required-purification-rounds}. For fixed association and generation-rate allocation, additional rounds cannot increase the purification yield or reduce memory occupancy. Selecting the minimum number therefore preserves all constraints without decreasing the objective.
    
    Algorithm \ref{alg:optimal_K} determines $K_{n,j}^{\star}$ by evaluating the Bell-coefficient recursions sequentially, starting from $\tilde{{\lambda}}_{n,j}^{0}={\lambda}''_{n,j}$ and $F_{n,j}^{0}=(\tilde{\lambda}_{n,j}^{0})_{\mathrm A}$. According to the adopted eligibility rule, links with $F_{n,j}^{0}\leq0.5$ are excluded. Eligible links that cannot meet the fidelity requirement within $K^{\max}$ rounds are also excluded. The algorithm uses $K_{n,j}^{\star}=-1$ only as an exclusion marker and requires at most $\mathcal O(K^{\max})$ operations per link.
    \begin{algorithm}[t]
    \small
    \caption{: Optimal Purification Rounds}
    \label{alg:optimal_K}
    \begin{algorithmic}[1]
    \Require $F_j^{{{\min}}}$, $K^{\max}$,
    $\tilde{{\lambda}}_{n,j}^{0}
    =\lambda''_{n,j}$ for all $(n,j)$
    \Ensure $\{K_{n,j}^{\star}\}$; $-1$ indicates exclusion
    \For{each link $(n,j)\in\mathcal N\times\mathcal U$}
        \State $K_{n,j}^{\star}\gets-1$, $k\gets0$,
        $F_{n,j}^{0}\gets
        (\tilde{\lambda}_{n,j}^{0})_{\mathrm A}$
        \If{$F_{n,j}^{0}>0.5$}
            \While{$F_{n,j}^{k}<F_j^{{{\min}}}$
            \textbf{and} $k<K^{\max}$}
                \State Compute
                $\tilde{{\lambda}}_{n,j}^{k+1}$
                using \eqref{eq:dejmps-coefficients-k}-\eqref{eq:purification-k}
                \State $k\gets k+1$,
                $F_{n,j}^{k}\gets
                (\tilde{\lambda}_{n,j}^{k})_{\mathrm A}$
            \EndWhile
            \If{$F_{n,j}^{k}\geq F_j^{{{\min}}}$}
                \State $K_{n,j}^{\star}\gets k$
            \EndIf
        \EndIf
    \EndFor
    \end{algorithmic}
    \end{algorithm}

%%%%%%%%%%%%%%%%%%%%%%%%%%%%%%%%%%%%%%%%%%%%%%%
    \noindent\textbf{AO Method for Joint Rate Allocation and Association:}
    After determining $K_{n,j}^{\star}$, Problem \eqref{35} is reduced to:
    \begin{equation}
    \begin{aligned}
    \max_{\{x_{n,j},r_{n,j}\}}\quad
    &\sum_{n\in\mathcal N}\sum_{j\in\mathcal U}
    D_{n,j}(K_{n,j}^{\star})\\
    \text{s.t.}\quad
    &\mathrm{C1},\mathrm{C2},
    \mathrm{C4}\text{-}\mathrm{C8}.
    \end{aligned}
    \label{eq:reduced-problem}
    \end{equation}
    All $K_{n,j}$-dependent quantities are evaluated at $K_{n,j}^{\star}$, and infeasible links remain inactive. Constraints $\mathrm{C3}$ and $\mathrm{C9}$ are satisfied by this construction.    
    \begin{proposition}\label{prop:nphard}
    Problem \eqref{eq:reduced-problem} is NP-hard.
    \end{proposition}
    \begin{proof}
    We reduce the bin-packing decision problem to the feasibility problem associated with~\eqref{eq:reduced-problem}. Given positive integer item sizes $a_j$, a bin capacity $B$, and a bin limit $b$, construct $b$ QBSs and one QU per item. Set the association limit in $\mathrm{C6}$ to one, let all links satisfy the fidelity requirement without purification, and, since \eqref{eq:reduced-problem} is defined for arbitrary given link coefficients, assign identical delivery probabilities $s_{n,j}=s>0$. Set $R_n^{\max}=B$ and $R_j^{{{\min}}}=sa_j$, and choose memory capacities large enough that $\mathrm{C4}$ and $\mathrm{C5}$ are inactive. 
    Since $R_j^{{{\min}}}>0$, every QU must associate with exactly one QBS, which must allocate $r_{n,j}\geq a_j$. Therefore, a feasible allocation exists if and only if the items can be packed into at most $b$ bins of capacity $B$. The construction is polynomial, and bin packing is strongly NP-complete. Hence, deciding the feasibility of \eqref{eq:reduced-problem} is NP-hard, and so is \eqref{eq:reduced-problem}. 
    \end{proof}
    The reduced problem remains computationally challenging due to the coupling between association and generation-rate allocation. We therefore develop an AO method that alternates between generation-rate allocation for fixed associations and association optimization for fixed generation rates, as outlined below.
%-
     \subsubsection{Entanglement Generation-Rate Allocation Subproblem}
    Given fixed QBS-QU associations $x_{n,j}$ and precomputed purification rounds $K_{n,j}^{\star}$, the generation-rate allocation subproblem is:
    \begin{equation}
    \begin{aligned}
    \max_{\{r_{n,j}\}}\quad
    & \sum_{n\in\mathcal N}\sum_{j\in\mathcal U}
    D_{n,j}(K_{n,j}^{\star})\\
    \text{s.t.}\quad
    & \mathrm{C1},\mathrm{C2},\mathrm{C4},
      \mathrm{C5},\mathrm{C8}.
    \end{aligned}
    \label{subproblem-continuous}
    \end{equation} 
    The objective and constraints are linear in $r_{n,j}$. Hence, this subproblem is a linear program and, when feasible, can be solved optimally using Gurobi.
%-
\subsubsection{QBS-QU Association Subproblem} 
    Given fixed generation rates $r_{n,j}$ and precomputed purification rounds $K_{n,j}^{\star}$, the association subproblem is:
    \begin{equation}
    \begin{aligned}
    \max_{\{x_{n,j}\}}\quad
    & \sum_{n\in\mathcal N}\sum_{j\in\mathcal U}
    D_{n,j}(K_{n,j}^{\star})\quad \text{s.t.}\quad
    & \mathrm{C1}\text{-}\mathrm{C7},
     \end{aligned}
    \label{subproblem-association}
    \end{equation}
    where $K_{n,j}$ is replaced by $K_{n,j}^{\star}$ in all applicable constraints, and infeasible links remain inactive. For fixed generation rates, the objective and constraints are linear in $x_{n,j}$, making this subproblem a binary linear program.   
    To address this combinatorial subproblem, we construct a conservative QUBO representation using quantized linear constraints. QUBO problems can be addressed using Ising-type solvers, including quantum annealers and quantum-inspired classical heuristics \cite{glover2018tutorial}. Among these solvers, we adopt dSB, a quantum-inspired heuristic implemented on classical hardware \cite{goto2019combinatorial,goto2021high}. Its dynamical updates are parallelizable across trajectories, and its computational budget can be controlled through the number of trajectories and evolution steps, which makes dSB suitable for the repeated association updates within the AO framework.
    
    We construct the QUBO representation using quadratic penalty terms \cite{glover2018tutorial,de2024optimized}.  For fixed generation rates and purification rounds, define $c_{n,j}=r_{n,j}s_{n,j} \eta_{n,j}^{(K_{n,j}^{\star})}$, so that $D_{n,j}(K_{n,j}^{\star})=c_{n,j}x_{n,j}$. Only eligible links are retained as decision variables.  The inequalities in $\mathrm{C1}$, $\mathrm{C2}$, and $\mathrm{C4}$-$\mathrm{C6}$ are indexed by $h\in\mathcal H$ and written as $\sum_{n,j}\bar a_{h,n,j}x_{n,j}\leq\bar b_h$, where $\mathrm{C1}$ is first multiplied by $-1$. For a quantization resolution $\Delta_h>0$, define  $a_{h,n,j} = \left\lceil\frac{\bar a_{h,n,j}} {\Delta_h}\right\rceil$  and $b_h= \left\lfloor\frac{\bar b_h}{\Delta_h}\right\rfloor$. This rounding tightens each inequality because $x_{n,j}\geq0$. Hence, every association satisfying the quantized constraints also satisfies the original constraints, although some originally feasible associations may be excluded.

    Each quantized inequality is converted into an equality using a nonnegative binary-encoded slack as follows:
    \begin{equation}
        S_h=\sum_{\ell=0}^{L_h-1}2^\ell z_{h,\ell}, \qquad z_{h,\ell}\in\{0,1\}, \end{equation}
        where $L_h=\left\lceil\log_2(S_h^{\max}+1)\right\rceil$ in which $ S_h^{\max} = b_h-\sum_{n,j}{{\min}}\{0,a_{h,n,j}\}$.  If $S_h^{\max}<0$, the quantized inequality is infeasible. If $S_h^{\max}=0$, no slack bits are required. The penalty for inequality $h$ is:
    \begin{equation}
    \varepsilon_h
    =
    P_h\left(
    \sum_{n,j}a_{h,n,j}x_{n,j}-b_h
    +\sum_{\ell=0}^{L_h-1}2^\ell z_{h,\ell}
    \right)^2,
    \label{eq:qubo-penalty}
    \end{equation}
    where $P_h>0$. The penalized QUBO is:
    \begin{equation}
    {\min}_{\boldsymbol x,\boldsymbol z}
    -\sum_{n,j}c_{n,j}x_{n,j}
    +\sum_{h\in\mathcal H}\varepsilon_h.
    \label{eq:association-qubo}
    \end{equation}
    Here, $\boldsymbol x$ and $\boldsymbol z$ collect the binary association and slack variables, respectively. Each penalty is the square of an affine expression, yielding a quadratic objective. 
    Every penalty residual is an integer. Thus, choosing $P_h>\sum_{n,j}c_{n,j}$ for all $h$ guarantees that every global QUBO minimizer satisfies the quantized constraints whenever they are jointly feasible. Smaller weights may improve numerical search performance, but do not retain this guarantee. Decoded associations are therefore checked against the original constraints.

    Let $\mathbf q\in\{0,1\}^{D}$ collect all association and slack variables, where $D$ is the number of eligible links plus $\sum_hL_h$. After dropping a constant term, the QUBO is:
    \begin{equation}
    {\min}_{\mathbf q\in\{0,1\}^{D}}
    E_{\mathrm Q}(\mathbf q)
    =
    \mathbf q^{\mathsf T}\mathbf Q\mathbf q,
    \end{equation}
    where $\mathbf Q$ is symmetric. Substituting $q_i=(1+\sigma_i)/2$, with $\sigma_i\in\{-1,+1\}$, we can convert the problem into an equivalent Ising problem, which can be solved using dSB. The corresponding Ising energy is:
    \begin{equation}
    E_{\mathrm I}(\boldsymbol\sigma)
    =
    \sum_{i<\ell}J_{i\ell}\sigma_i\sigma_\ell
    +\sum_{i=1}^{D}h_i\sigma_i+C,
    \label{eq:ising}
    \end{equation}
    where
    $
    J_{i\ell}=\frac{Q_{i\ell}}{2}\quad(i\neq\ell)$,
    $ J_{ii}=0$, and $    h_i=\frac12\sum_{\ell=1}^{D}Q_{i\ell}$.
    
    The constant $C$ does not affect the minimizer. For numerical scaling, $\mathbf J$ and $\mathbf h$ are divided by the same positive factor, yielding $\widetilde{\mathbf J}$ and $\widetilde{\mathbf h}$ without changing the minimizing configuration.

    For each spin, dSB introduces position and momentum variables $u_i$ and $v_i$, initialized to small random values. Under the energy convention in~\eqref{eq:ising}, the updates are:
    \begin{equation}
    \begin{aligned}
    v_i^{(t+1)}
    ={}&v_i^{(t)}
    +\Delta t\Bigg[
    -(a_0-a_t)u_i^{(t)}\\
    &\quad-c_0\left(
    \sum_{k=1}^{D}\widetilde J_{ik}
    \operatorname{sgn}(u_k^{(t)})
    +\widetilde h_i
    \right)\Bigg],
    \end{aligned}
    \label{eq:dsb-momentum}
    \end{equation}
    followed by:
    \begin{equation}
    u_i^{(t+1)}
    =
    u_i^{(t)}+\Delta t\,a_0v_i^{(t+1)},
    \label{eq:dsb-position}
    \end{equation}
    where $a_0,c_0>0$, $\Delta t$ is the integration step, and $a_t=a_0t/T$ for $t=0,\ldots,T-1$. If $|u_i^{(t+1)}|>1$, its position is clipped to $\operatorname{sgn}(u_i^{(t+1)})$ and its momentum is reset to zero. The final binary variables are $\sigma_i=\operatorname{sgn}(u_i^{(T)})$ and $q_i=\frac{1+\sigma_i}{2}$ with $\operatorname{sgn}(0)=+1$.

    We run $A$ independently initialized dSB trajectories in parallel and check each decoded association against the original constraints at the fixed generation rates. The feasible association with the largest delivered rate $\sum_{n,j}c_{n,j}x_{n,j}$ is passed to the AO update described below. Links with $c_{n,j}=0$ do not affect the QUBO objective and may be activated by dSB whenever the constraints permit, after which \eqref{subproblem-continuous} can assign them positive rates.

    \subsubsection{AO Algorithm}
   Starting from a feasible association and rate-allocation pair, each AO iteration $i$ applies dSB to the association subproblem with fixed generation rates. The feasible candidate with the highest delivered rate is selected, and its generation rates are reoptimized by solving \eqref{subproblem-continuous}. The update is accepted only if the objective does not decrease; otherwise, or if no feasible candidate is found, the previous pair is retained. The procedure terminates when the absolute change in objective value between consecutive iterations is at most $\epsilon$ or the maximum iteration count $I_{\mathrm{AO}}^{\max}$ is reached. Algorithm~\ref{alg:ao_sb} summarizes the procedure. 

    \begin{algorithm}[t]
    \small
    \caption{AO for Joint Association and Rate Allocation}
    \label{alg:ao_sb}
    \begin{algorithmic}[1]
    \Require Network parameters, $\{K_{n,j}^{\star}\}$,
    $I_{\mathrm{AO}}^{\max}$, $\epsilon$, and QUBO/dSB settings
    \State Initialize feasible $\mathbf x$; solve \eqref{subproblem-continuous} for $\mathbf r$
    \State $\Phi({\mathbf x},{\mathbf r})\gets $ the value of the objective function in \eqref{eq:reduced-problem}.
    \For{$i=1$ to $I_{\mathrm{AO}}^{\max}$}
        \State $\Phi_{\mathrm{old}}\gets\Phi({\mathbf x},{\mathbf r})$
        \State Construct the QUBO at $\mathbf r$ and
        run $A$ dSB trajectories for $T$ steps
        \State Decode candidates and check original
        constraints at $\mathbf r$
        \If{feasible candidates exist}
            \State Select $\widehat{\mathbf x}$ with
            the highest delivered rate
            \State Solve \eqref{subproblem-continuous} for
            $\widehat{\mathbf r}$ at $\widehat{\mathbf x}$
            \If{$\Phi(\widehat{\mathbf x},\widehat{\mathbf r})
            \geq\Phi({\mathbf x},{\mathbf r})$}
                \State $(\mathbf x,\mathbf r,\Phi)\gets
                (\widehat{\mathbf x},\widehat{\mathbf r},
                \Phi(\widehat{\mathbf x},\widehat{\mathbf r}))$
            \EndIf
        \EndIf
        \If{$|\Phi-\Phi_{\mathrm{old}}|\leq\epsilon$}
            \State \textbf{break}
        \EndIf
    \EndFor
    \State \Return $\mathbf x,\mathbf r,\Phi$
    \end{algorithmic}
    \end{algorithm}

%-
\subsection{Computational Complexity }
%-
     By Proposition~\ref{prop:nphard}, problem~\eqref{eq:reduced-problem} is NP-hard. Let $E\leq NU$ denote the number of eligible links. Computing the purification rounds requires $\mathcal O(NUK^{\max})$ operations. At each AO iteration, problem \eqref{subproblem-continuous} is an LP with at most $E$ rate variables. Denote its solution cost by $\mathcal C_{\mathrm{LP}}$, which depends on the problem dimensions and numerical accuracy. 
    For problem \eqref{subproblem-association}, the QUBO contains $D=E+\sum_{h\in\mathcal H}L_h$ binary variables, including the slack bits. With a dense coupling matrix, each dSB step costs $\mathcal O(D^2)$ operations per trajectory. Thus, $A$ trajectories evolved for $T$ steps require $\mathcal O(ATD^2)$ operations. Denoting the QUBO construction cost by $\mathcal C_{\mathrm Q}$, the overall computational cost is:
    \begin{equation}
    \mathcal O\!\left(
    NUK^{\max}
    +
    I_{\mathrm{AO}}\left[
    \mathcal C_{\mathrm{LP}}
    +\mathcal C_{\mathrm Q}
    +ATD^2
    \right]\right),
    \end{equation}
    where $I_{\mathrm{AO}}\leq I_{\mathrm{AO}}^{\max}$ is the number of executed AO iterations, and $D$ and the component costs may be taken as their maximum values across AO iterations. The independent trajectories and coupling computations support parallel implementation. This analysis characterizes the heuristic's computational cost, but AO-dSB does not guarantee global optimality.  For fixed $A$ and $T$, the dSB search cost grows quadratically with the QUBO dimension, providing a controllable computational budget for association updates. 
\vspace{-0.75em}
%-
\section{Performance evaluation}\label{sec simulation}
%-
     We evaluated the proposed purification-aware multi-connectivity architecture and the associated optimization method under different parameter settings. QBSs and QUs were randomly deployed within a \(600~\mathrm{m}\times600~\mathrm{m}\) square area, subject to QBS--QU link distances in \([150,550]\) m. Unless otherwise specified, the maximum generation capacity of each QBS, $R_n^{\max}$, was randomly selected from $[0.5,1]\times10^7$ pairs/s, and the minimum rate requirement of each QU, $R_j^{{{\min}}}$, was selected from $[2,4]\times10^3$ pairs/s. QUs' minimum fidelity requirements, $F_j^{{{\min}}}$, were independently selected from $[0.8,0.99]$. Each QBS and QU had a quantum memory capacity of $30$ and $10$ qubits, respectively.
    The initial fidelity $F_{n,j}=(\lambda_{n,j})_{\mathrm A}$ on link $(n,j)$ was selected from $(0.5,0.9995)$. The remaining Bell-state coefficients were initialized with equal values such that $(\lambda_{n,j})_{\mathrm B}=(\lambda_{n,j})_{\mathrm C}=(\lambda_{n,j})_{\mathrm D}=[1-(\lambda_{n,j})_{\mathrm A}]/3$. The flying-qubit depolarizing probability $(p_2)_{n,j}$ was selected from $(0.001,0.01)$.
    Results were averaged over $1000$ independent snapshots, with QU locations regenerated for each snapshot. The remaining parameters are summarized in Table \ref{Simulation}. 
    \begin{table}[t]
    \caption{Summary of parameters used in simulations \cite{chehimi2025reconfigurable,9573460,farid2007outage,4432329}}
    \label{Simulation}
    \centering
    \footnotesize
    \renewcommand{\arraystretch}{1.05}
    \setlength{\tabcolsep}{4pt}
    \begin{tabular}{l|c}
    \hline
    \textbf{Parameter} & \textbf{Value} \\    \hline    \hline
    Optical wavelength, $\lambda_{\mathrm{FSO}}$    & $1550$ nm \\    \hline
    Atmospheric attenuation coefficient, $\kappa$    & $0.43$ dB/km \\    \hline
    Receiver aperture radius, $a$    & $0.25$ m \\    \hline
    Angular pointing-jitter std. dev. per axis, $\sigma_\theta$    & $1$ mrad \\  
\hline
 Receiver responsivity,$\mathcal{R}$& 0.95  
\\
\hline
    Beam-divergence half-angle, $\theta_d$    & $8$ mrad \\    \hline
    Refractive-index structure parameter, $C_n^2$    & $5\times10^{-14}\,\mathrm{m}^{-2/3}$ \\    \hline
       Memory coherence times, $T_{\mathrm s},T_{\mathrm u}$    & $2.43$ ms \\    \hline
    Initial processing delay, $T_{\mathrm p}$    & $4\,\mu\mathrm{s}$ \\    \hline
    Channel-gain threshold, $\eta_{\mathrm{th}}$     & $0.05$ \\   \hline
    Maximum purification rounds, $K^{\max}$ & $6$ \\ 
    \hline
    \end{tabular}
    \end{table}
\vspace{-0.75em}    
%-
\subsection{Convergence Analysis}
\begin{figure}[t!]
    \centering
    \includegraphics[width=0.7\linewidth]{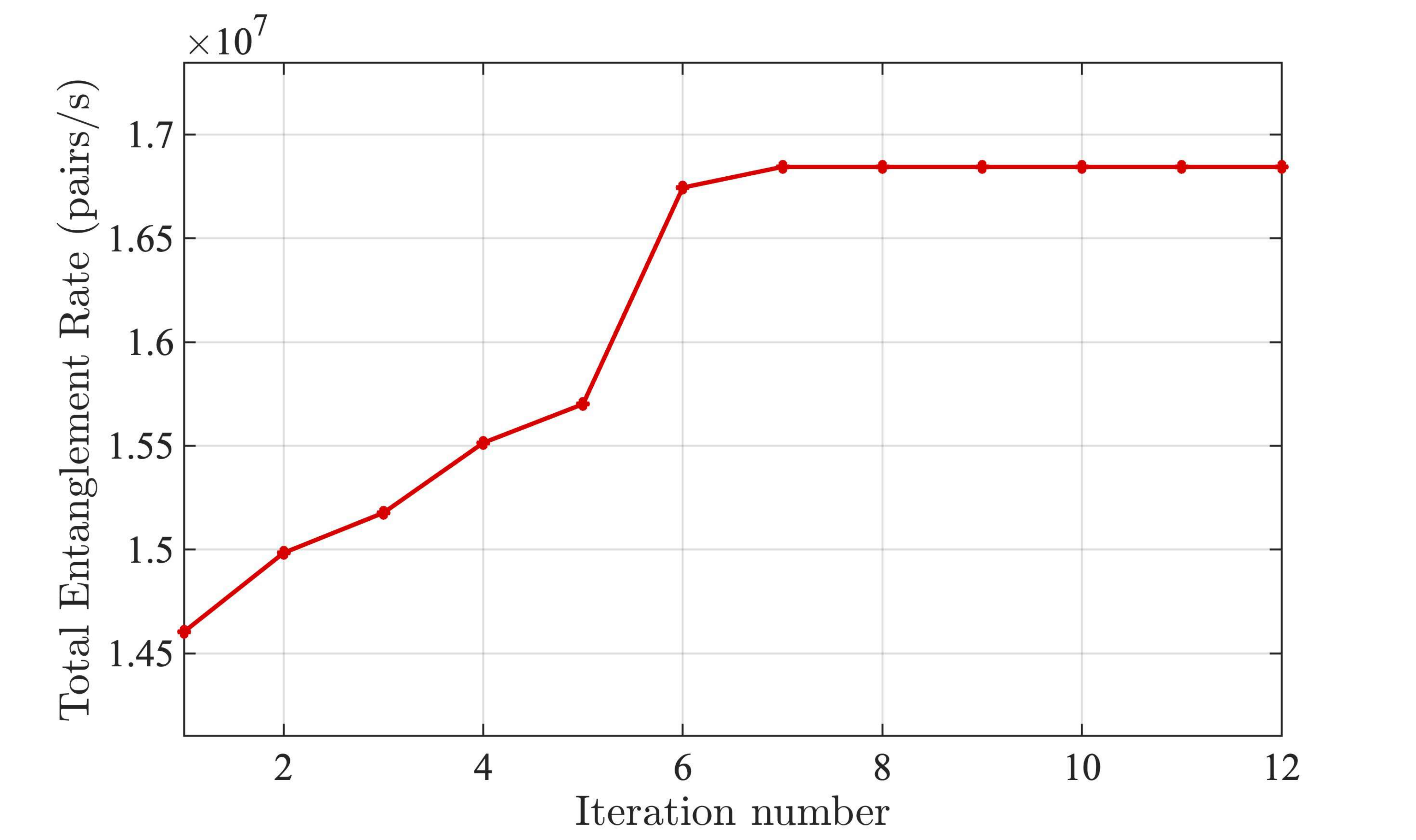}
    \caption{\centering AO convergence for $N=7$ and $U=15$.}
    \label{fig:ao_conv}
\end{figure}

%-
Fig.~\ref{fig:ao_conv} illustrates the convergence behavior of the proposed AO algorithm. As can be seen, the total delivered entanglement rate increased during the initial iterations and stabilized after approximately seven iterations, demonstrating rapid empirical convergence for the considered snapshot.

\vspace{-0.75em}
%-
\subsection{Multiple Connectivity Analysis}
\begin{figure}
\centering   \includegraphics[width=0.7\linewidth]{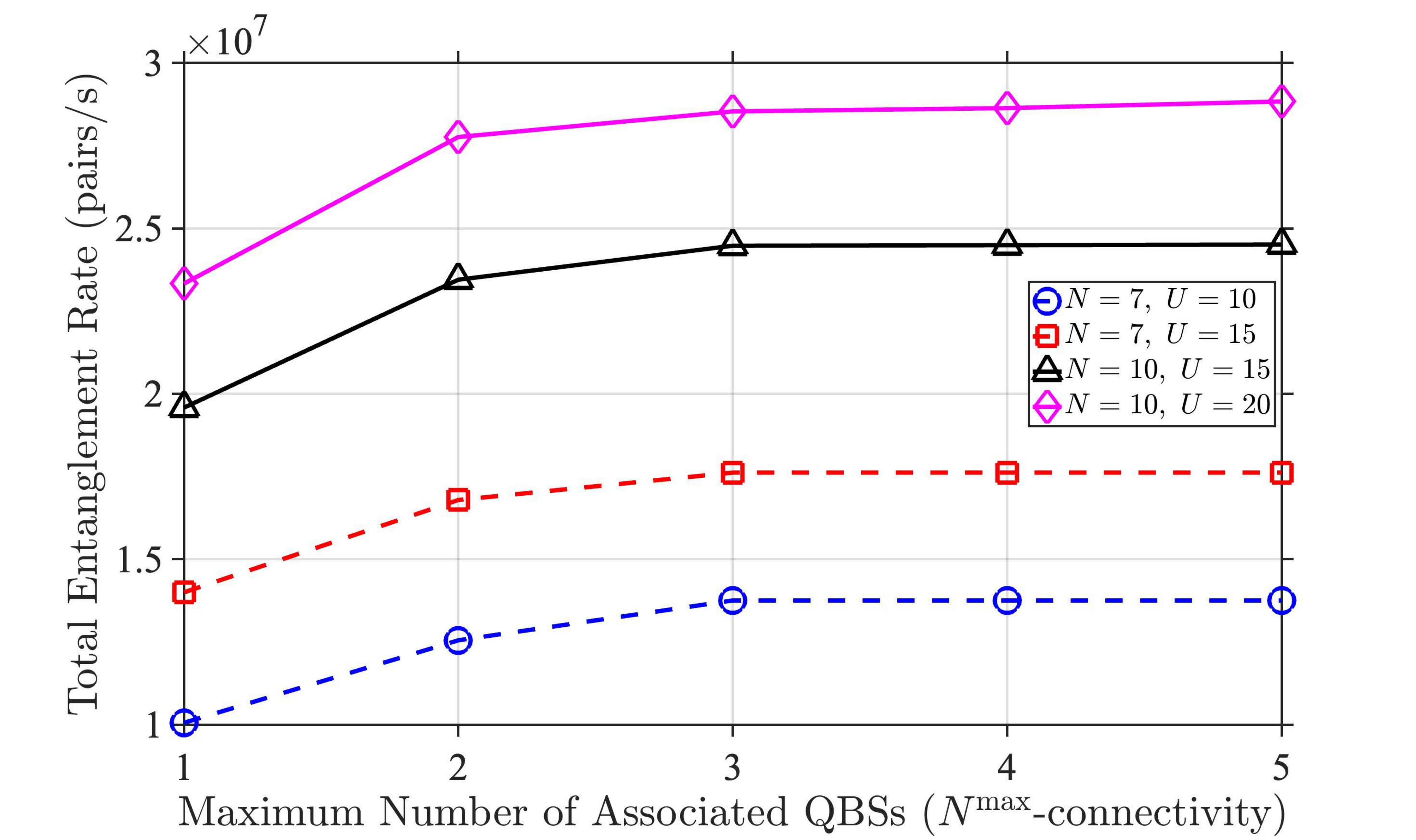}
\caption{Effect of the maximum number of associated QBSs per QU on the total entanglement rate for different network configurations.}
    \label{connectivity}
\end{figure}

%-
Fig.~\ref{connectivity} shows the total delivered entanglement rate achieved by the proposed AO algorithm as the maximum number of QBS associations per QU increases from $1$ to $5$. We considered four network configurations: $(N,U)=(7,10)$, $(7,15)$, $(10,15)$, and $(10,20)$. Increasing the association limit from $1$ to $3$ improved the total delivered rate by approximately $37\%$, $26\%$, $25\%$, and $22\%$, respectively. Further increases provided only marginal gains, suggesting that additional association flexibility offered limited benefit under the considered constraints. Thus, allowing up to $3$ QBS associations per QU captured most of the observed gains in these configurations, so it was adopted for the subsequent evaluations.

\vspace{-0.75em}
%-
\subsection{Optimality Gap Analysis}
%-
    We compared the proposed AO algorithm, denoted by AO-dSB, with the optimal solution obtained using Gurobi and the AO benchmark proposed in \cite{thenuwara2026entanglement}, denoted by AO-classical. The latter relaxes the binary association variables and adds a penalty term to the objective to encourage binary solutions. The resulting nonconvex problem is solved iteratively using majorization-minimization until convergence. All methods used the same purification-aware model and constraints. 
    
\begin{figure}[!t]
    \centering
    
    \includegraphics[width=0.7\linewidth]{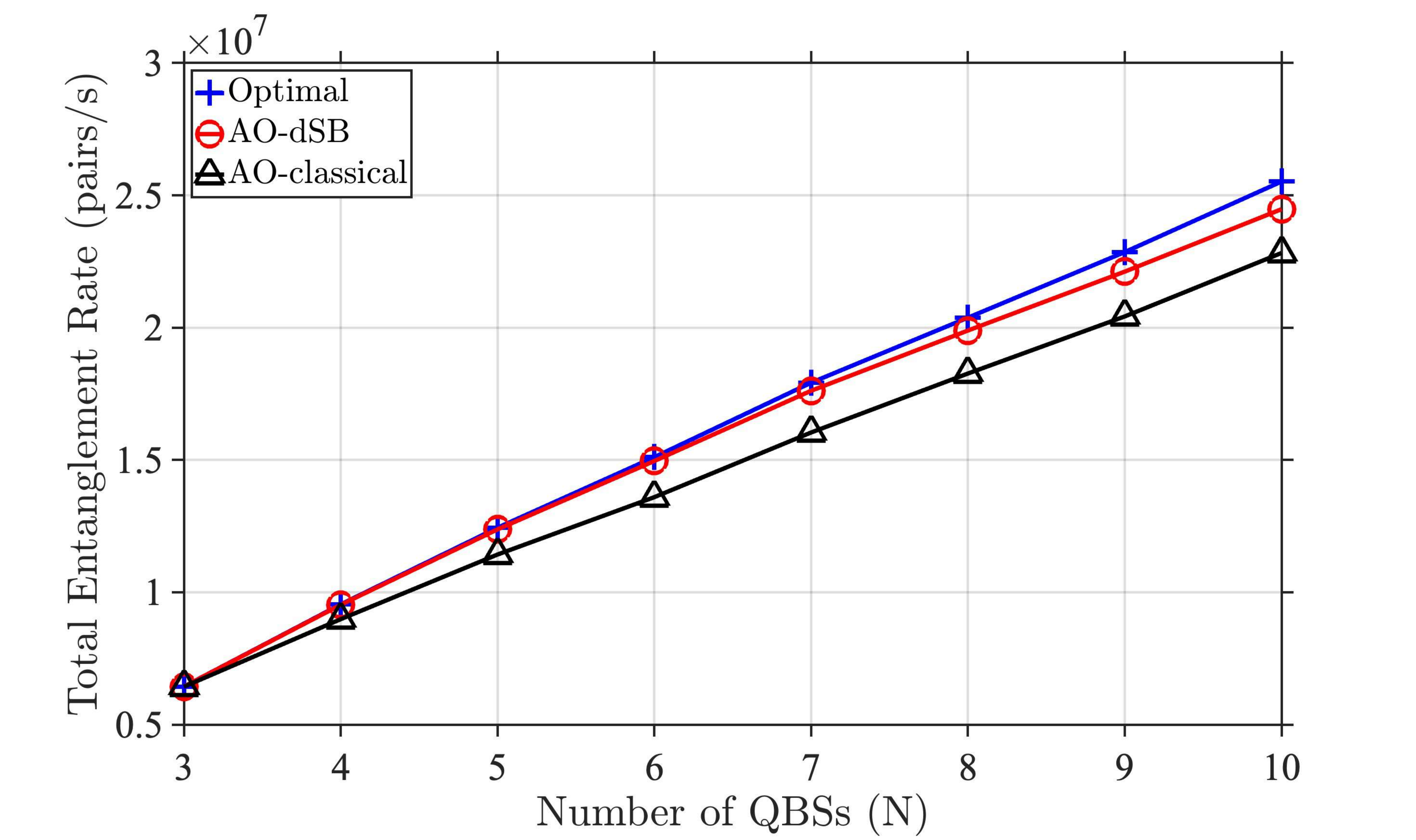}
    \caption{Total entanglement rate vs. number of QBSs when $U = 15$.}
    \label{fig:N_curve}
    \vspace{-4mm}
    \end{figure}

    Fig.~\ref{fig:N_curve} shows that the total delivered entanglement rate increased with the number of QBSs. The relative optimality gap of AO-dSB increased from approximately $0.01\%$ at $N=3$ to $4.10\%$ at $N=10$. The corresponding AO-classical gaps were $5.40\%$ and $10.87\%$, respectively.

\begin{figure}[!t]
    \centering    \includegraphics[width=0.7\linewidth]{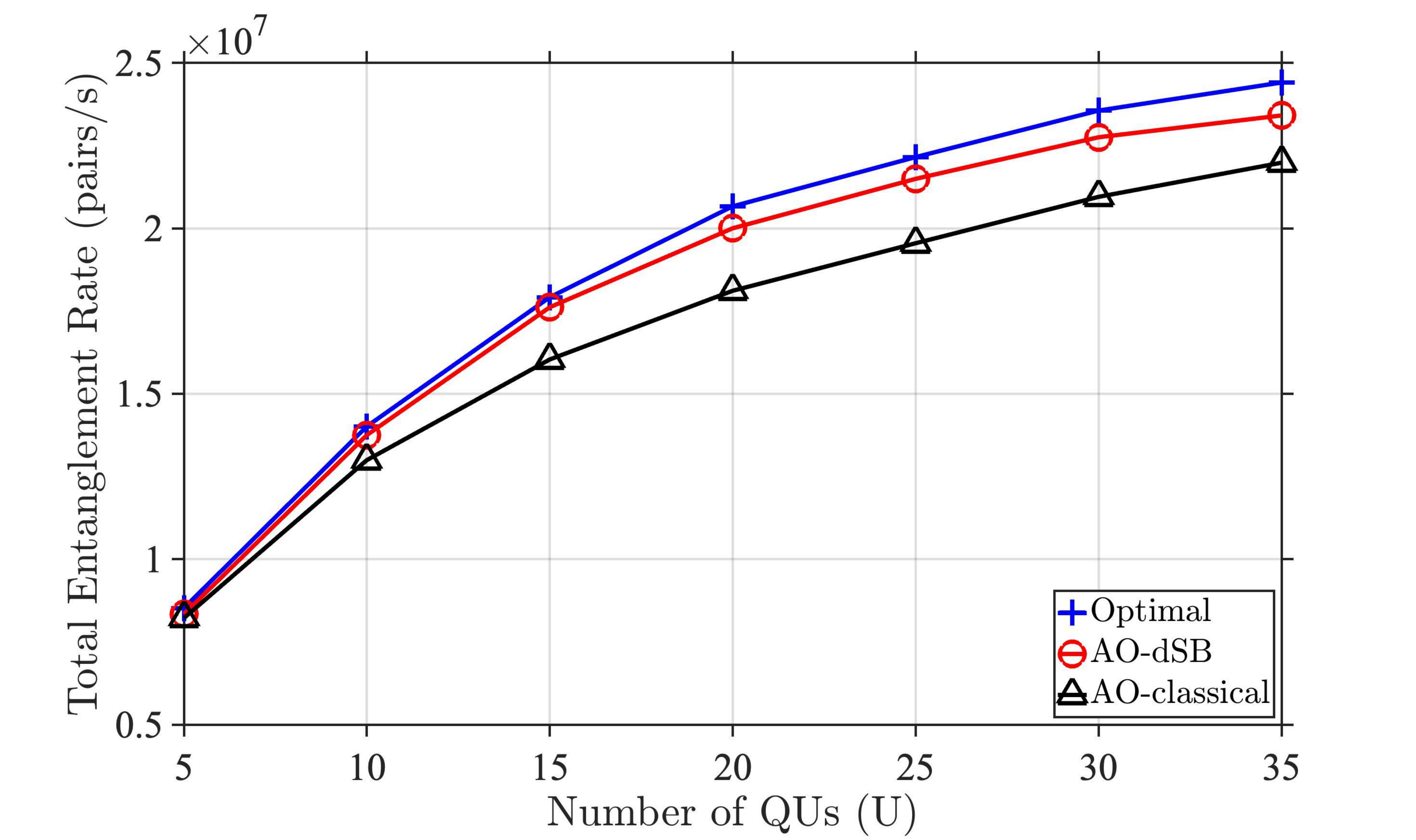}
    \caption{Total entanglement rate vs. number of QUs when $N=7$.}
    \label{fig:U_curve}
    \end{figure}

    Fig.~\ref{fig:U_curve} illustrates that the total delivered rate increased with the number of QUs, with diminishing gains. AO-dSB maintained an optimality gap of approximately $4.10\%$ or less over the evaluated range, whereas the AO-classical gap was $12.35\%$ at $U=20$ and was $9.93\%$ at $U=35$. Thus, AO-dSB achieved solutions closer to the optimum than AO-classical in the considered configurations.

%-
\subsection{Effects of Purification, Fidelity Requirements, and Memory Capacity}
\begin{figure}[!t]
    \centering   \includegraphics[width=0.7\linewidth]{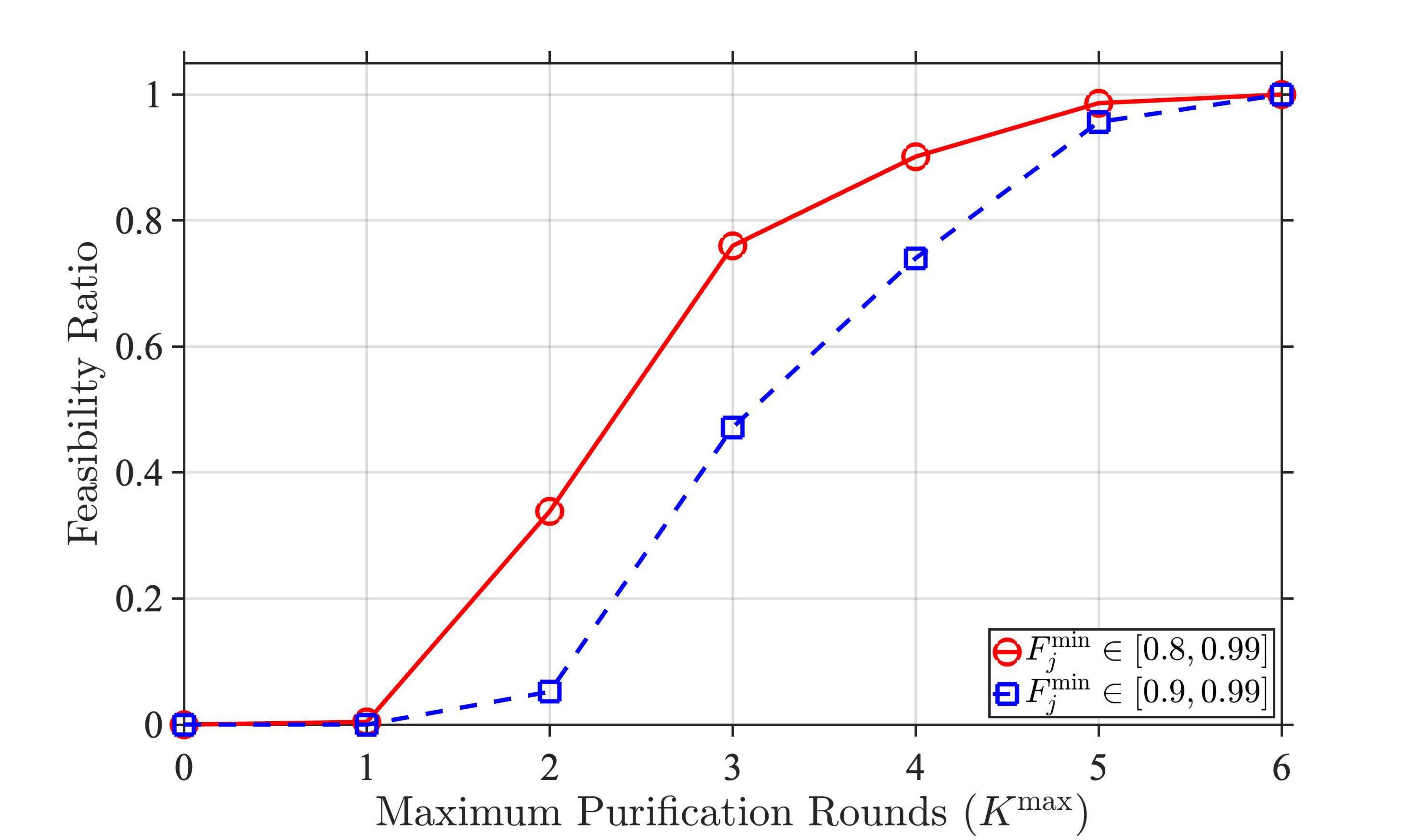}
    \caption{Feasibility ratio vs. the maximum number of purification rounds when $N=7$ and $U=15$.}
    \label{fig:F_curve}
        \vspace{-4mm}
    \end{figure}

%-
    Fig.~\ref{fig:F_curve} illustrates the effect of the maximum number of purification rounds, $K^{\max}$, on the feasibility ratio for a network with $N=7$ QBSs and $U=15$ QUs. The feasibility ratio is defined as the fraction of network snapshots for which~\eqref{eq:reduced-problem} admitted a solution satisfying all constraints. Without purification ($K^{\max}=0$), no snapshot was feasible, which highlighted the necessity of purification in the considered setting. As $K^{\max}$ increased, the feasibility ratio improved because more purification rounds allowed additional QBS-QU links to satisfy their fidelity requirements. The ratio rose most steeply between $K^{\max}=2$ and $3$ and reached unity at $K^{\max}=6$ for both fidelity requirement ranges. The feasibility ratio was higher for the lower fidelity requirement range, since less stringent requirements could be satisfied with fewer purification rounds.

    \begin{figure}
    \centering   \includegraphics[width=0.7\linewidth]{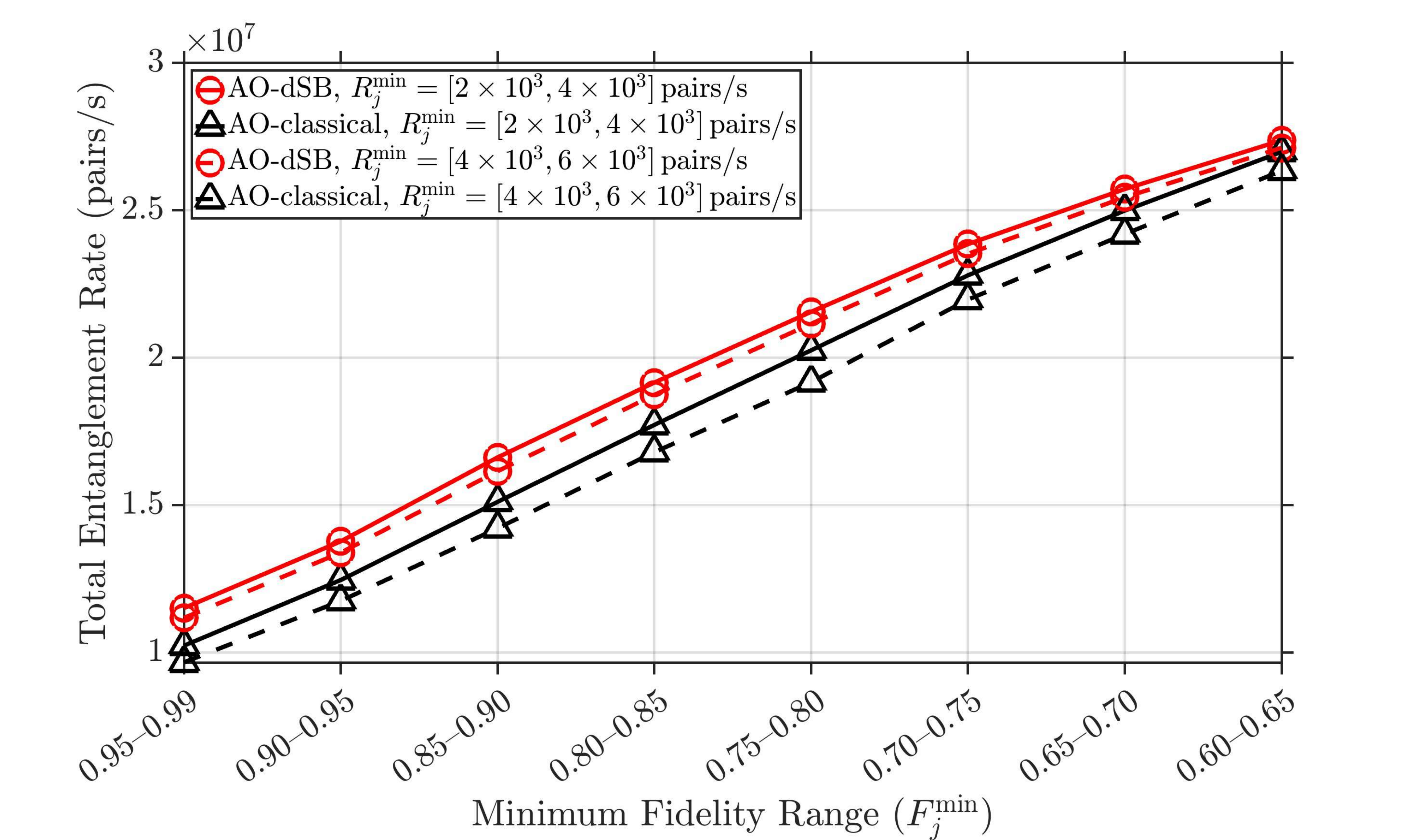}
    \caption{Total entanglement rate vs. $F^{\min}_j$ ranges, when $N=7$ and $U=15$.}
        \label{fidelity}
            \vspace{-4mm}
    \end{figure}
    
    \begin{figure}
    \centering   \includegraphics[width=0.7\linewidth]{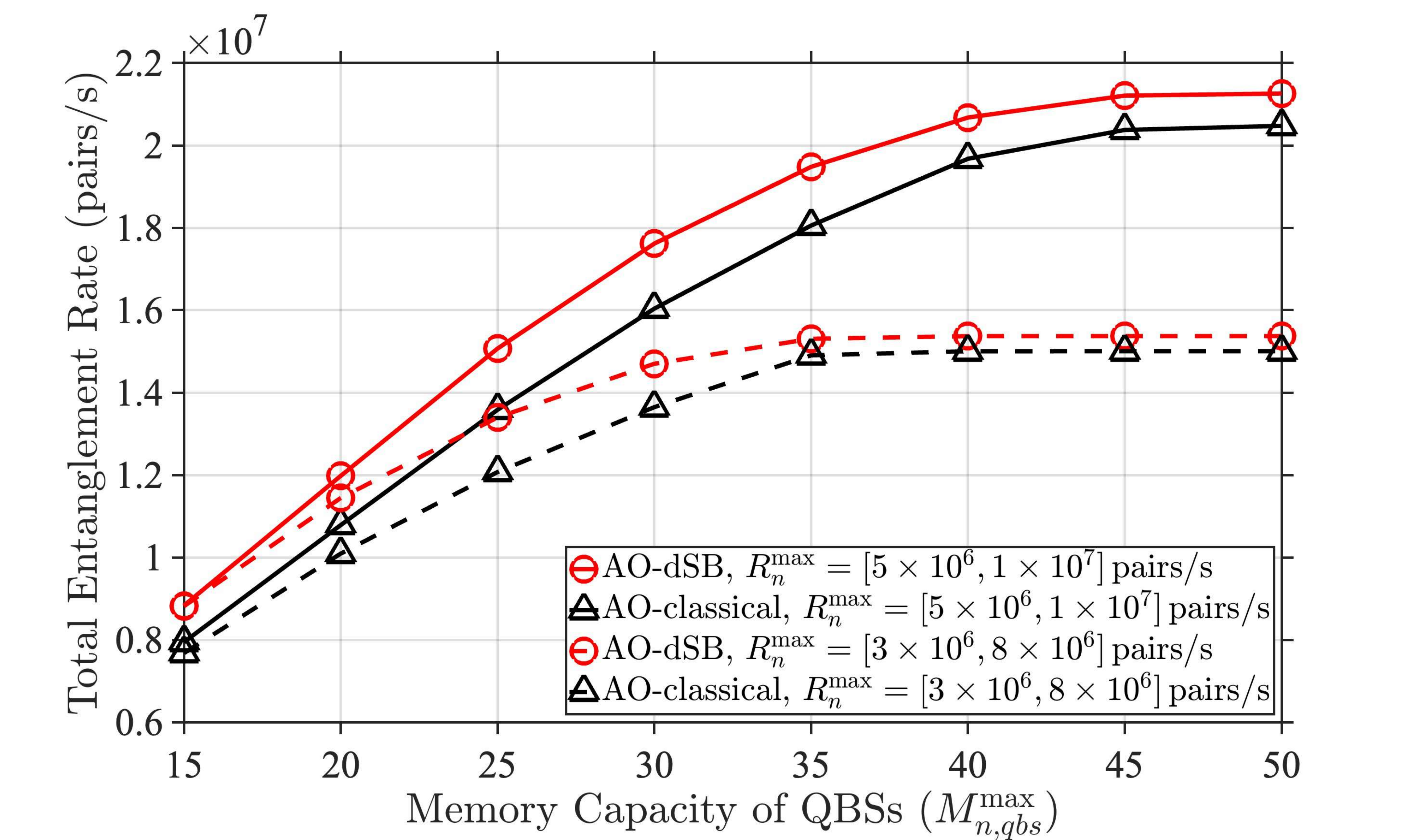}
    \caption{Total entanglement rate vs. QBSs' memory capacity, when $N=7$ and $U=15$.}
        \label{memory}
    \end{figure}

    Fig.~\ref{fidelity} shows the total delivered entanglement rate for different minimum fidelity ranges and two minimum-rate settings. Relaxing the fidelity requirements from $[0.95,0.99]$ to $[0.60,0.65]$ increased the delivered rate. Stricter requirements required additional purification rounds or rendered some links infeasible. Each additional round reduced the expected pair yield, thereby limiting the delivered rate. 
    This trend held for both $R_j^{{{\min}}}\in[2\times10^3,4\times10^3]$ and     $[4\times10^3,6\times10^3]$ pairs/s. Higher minimum-rate requirements yielded slightly lower total rates, consistent with reduced allocation flexibility as more resources must be reserved to meet individual QUs' demands.

    Fig.~\ref{memory} examines the effect of QBS memory capacity for two generation-capacity ranges. Increasing memory capacity initially improved the delivered rate by relaxing the storage constraints. For $R_n^{\max}\in[3\times10^6,8\times10^6]$ pairs/s, the rate began to saturate at approximately $M_{n,\mathrm{qbs}}^{\max}=35$-$40$ qubits. For the higher range, $[5\times10^6,10^7]$ pairs/s, saturation occurred around $45$-$50$ qubits. This shift was consistent with higher generation capacities requiring more memory before further increases in storage offered little benefit.
%--
\section{Conclusion}\label{Conclusion}
%--
    We have studied entanglement-rate maximization in a multi-connected wireless quantum network with purification. In particular, we have developed a purification-aware model for FSO-based QBS--QU links that captures memory dephasing, flying-qubit depolarization, multi-round DEJMPS purification, and inter-round decoherence. We have used this model to formulate a joint association and generation-rate allocation problem. We have shown that the purification-round decision can be determined independently through link-specific yield and memory coefficients and proved that the resulting problem is NP-hard. We have proposed an AO framework that combines linear programming for rate allocation with a QUBO-based association step solved by dSB. Simulations show that no network snapshot was feasible without purification under the considered settings. Furthermore, three-connectivity captures most of the multi-connectivity gain, achieving a 22\%--37\% higher total entanglement rate than single-connectivity. The proposed AO-dSB framework also converges rapidly and remains within approximately 4.1\% of the optimal solution, outperforming a classical AO method.
\appendices

%-
\section{}\label{appendix-a}
%-
    \textbf{Proof of Lemma 1:} We apply the dephasing channel $\mathcal C_1$ to the matter qubit and the depolarizing channel $\mathcal C_2$ to the flying qubit. First, applying $\mathcal C_1$ to the initial shared state $\rho_{n,j}$ yields:
    \begin{equation}
    \label{eq20}
    \rho'_{n,j}= \left(1-(p_1)_{n,j}\right)\rho_{n,j}
    + (p_1)_{n,j} \left(Z \otimes I\right)\rho_{n,j}\left(Z \otimes I\right).
    \end{equation}
    The Bell-state projectors have the following expansions:
    \[
    \begin{aligned}
    \boldsymbol{\Phi}_{\mathrm{A}}
    &= \frac{1}{2}\Big(
    |00\rangle\langle 00|
    + |00\rangle\langle 11|
    + |11\rangle\langle 00|
    + |11\rangle\langle 11|
    \Big),\\
    \boldsymbol{\Phi}_{\mathrm{B}}
    &= \frac{1}{2}\Big(
    |00\rangle\langle 00|
    - |00\rangle\langle 11|
    - |11\rangle\langle 00|
    + |11\rangle\langle 11|
    \Big),\\
    \boldsymbol{\Phi}_{\mathrm{C}}
    &= \frac{1}{2}\Big(
    |01\rangle\langle 01|
    + |01\rangle\langle 10|
    + |10\rangle\langle 01|
    + |10\rangle\langle 10|
    \Big),\\
    \boldsymbol{\Phi}_{\mathrm{D}}
    &= \frac{1}{2}\Big(
    |01\rangle\langle 01|
    - |01\rangle\langle 10|
    - |10\rangle\langle 01|
    + |10\rangle\langle 10|
    \Big).
    \end{aligned}
    \]
    Also, $(Z\otimes I)\boldsymbol{\Phi}_\alpha(Z\otimes I)  = \boldsymbol{\Phi}_\beta$ for all  $(\alpha,\beta) \in \{(\mathrm{A},\mathrm{B}),(\mathrm{B},\mathrm{A}), (\mathrm{C},\mathrm{D}),(\mathrm{D},\mathrm{C})\}$.
    Substituting this into~\eqref{eq20} gives:
    \begin{equation}
    \begin{aligned}
    \rho'_{n,j}
    &=
    \left[(1-(p_1)_{n,j})(\lambda_{n,j})_{\mathrm{A}}
    + (p_1)_{n,j}(\lambda_{n,j})_{\mathrm{B}}\right]\boldsymbol{\Phi}_{\mathrm{A}}\\
    &\quad+
    \left[(1-(p_1)_{n,j})(\lambda_{n,j})_{\mathrm{B}}
    + (p_1)_{n,j}(\lambda_{n,j})_{\mathrm{A}}\right]\boldsymbol{\Phi}_{\mathrm{B}}\\
    &\quad+
    \left[(1-(p_1)_{n,j})(\lambda_{n,j})_{\mathrm{C}}
    + (p_1)_{n,j}(\lambda_{n,j})_{\mathrm{D}}\right]\boldsymbol{\Phi}_{\mathrm{C}}\\
    &\quad+
    \left[(1-(p_1)_{n,j})(\lambda_{n,j})_{\mathrm{D}}
    + (p_1)_{n,j}(\lambda_{n,j})_{\mathrm{C}}\right]\boldsymbol{\Phi}_{\mathrm{D}}.
    \end{aligned}
    \label{eq:rho-prime}
    \end{equation}
    By defining
    $
    (\lambda'_{n,j})_{\alpha}
    =
    \left(1-(p_1)_{n,j}\right)(\lambda_{n,j})_{\alpha}
    +
    (p_1)_{n,j}(\lambda_{n,j})_{\beta}$, where $(\alpha,\beta)\in    \{(\mathrm A,\mathrm B),(\mathrm B,\mathrm A),       (\mathrm C,\mathrm D),(\mathrm D,\mathrm C)\}$, 
    \eqref{eq20} can be rewritten as:
    $
    \rho'_{n,j}
    =
    (\lambda'_{n,j})_{\mathrm{A}} \boldsymbol{\Phi}_{\mathrm{A}}
    +
    (\lambda'_{n,j})_{\mathrm{B}} \boldsymbol{\Phi}_{\mathrm{B}}
    +
    (\lambda'_{n,j})_{\mathrm{C}} \boldsymbol{\Phi}_{\mathrm{C}}
    +
    (\lambda'_{n,j})_{\mathrm{D}} \boldsymbol{\Phi}_{\mathrm{D}}
    $, which remains Bell diagonal.    
    Next, applying the depolarizing channel $\mathcal C_2$ to the flying qubit of $\rho'_{n,j}$ gives:
    \begin{equation}
    \label{eq23}
    \begin{aligned}
    \rho''_{n,j}
    ={}&
    \left(1-(p_2)_{n,j}\right)\rho'_{n,j}
    +
    \frac{(p_2)_{n,j}}{3}
    \Big[
    (I\otimes X)\rho'_{n,j}(I\otimes X)\\
    &\quad+
    (I\otimes Y)\rho'_{n,j}(I\otimes Y)
    +
    (I\otimes Z)\rho'_{n,j}(I\otimes Z)
    \Big].
    \end{aligned}
    \end{equation}
    Then we find the following:
    \[
    (I\otimes V)\boldsymbol{\Phi}_\alpha(I\otimes V)
    = \boldsymbol{\Phi}_\beta,
    \]
    where
    \[
    (\alpha,\beta)\in
    \begin{cases}
    \{(\mathrm{A},\mathrm{C}),(\mathrm{B},\mathrm{D}),
    (\mathrm{C},\mathrm{A}),(\mathrm{D},\mathrm{B})\}, & V=X,\\
    \{(\mathrm{A},\mathrm{D}),(\mathrm{B},\mathrm{C}),
    (\mathrm{C},\mathrm{B}),(\mathrm{D},\mathrm{A})\}, & V=Y,\\
    \{(\mathrm{A},\mathrm{B}),(\mathrm{B},\mathrm{A}),
    (\mathrm{C},\mathrm{D}),(\mathrm{D},\mathrm{C})\}, & V=Z.
    \end{cases}
    \]
    Substituting these expressions into \eqref{eq23}, the resulting state shared between QBS~$n$ and QU~$j$, conditional on successful photon reception, can be expressed as follows:    
    \begin{equation}
    \begin{aligned}
    \rho''_{n,j}
    &=
    \Big[
    (1-(p_2)_{n,j})(\lambda'_{n,j})_{\mathrm{A}}\\
    &\quad+
    \frac{(p_2)_{n,j}}{3}
    \big((\lambda'_{n,j})_{\mathrm{B}}
    +(\lambda'_{n,j})_{\mathrm{C}}
    +(\lambda'_{n,j})_{\mathrm{D}}\big)
    \Big]\boldsymbol{\Phi}_{\mathrm{A}}\\
    &\quad+
    \Big[
    (1-(p_2)_{n,j})(\lambda'_{n,j})_{\mathrm{B}}\\
    &\quad+
    \frac{(p_2)_{n,j}}{3}
    \big((\lambda'_{n,j})_{\mathrm{A}}
    +(\lambda'_{n,j})_{\mathrm{C}}
    +(\lambda'_{n,j})_{\mathrm{D}}\big)
    \Big]\boldsymbol{\Phi}_{\mathrm{B}}\\
    &\quad+
    \Big[
    (1-(p_2)_{n,j})(\lambda'_{n,j})_{\mathrm{C}}\\
    &\quad+
    \frac{(p_2)_{n,j}}{3}
    \big((\lambda'_{n,j})_{\mathrm{A}}
    +(\lambda'_{n,j})_{\mathrm{B}}
    +(\lambda'_{n,j})_{\mathrm{D}}\big)
    \Big]\boldsymbol{\Phi}_{\mathrm{C}}\\
    &\quad+
    \Big[
    (1-(p_2)_{n,j})(\lambda'_{n,j})_{\mathrm{D}}\\
    &\quad+
    \frac{(p_2)_{n,j}}{3}
    \big((\lambda'_{n,j})_{\mathrm{A}}
    +(\lambda'_{n,j})_{\mathrm{B}}
    +(\lambda'_{n,j})_{\mathrm{C}}\big)
    \Big]\boldsymbol{\Phi}_{\mathrm{D}}.
    \end{aligned}
    \label{eq:rho-double-prime-expanded}
    \end{equation}
    Define the resulting Bell-state coefficients as follows:
    \begin{equation}
    \begin{aligned}
    (\lambda''_{n,j})_{\alpha}
    ={}&
    \left(1-(p_2)_{n,j}\right)(\lambda'_{n,j})_{\alpha}\\
    &+
    \frac{(p_2)_{n,j}}{3}
    \sum_{\substack{
    \beta\in\{\mathrm A,\mathrm B,\mathrm C,\mathrm D\}\\
    \beta\neq\alpha}}
    (\lambda'_{n,j})_{\beta},
    \end{aligned}
    \label{eq:depolarizing-coefficients}
    \end{equation}
    where $\alpha\in\{\mathrm A,\mathrm B,\mathrm C,\mathrm D\}$.
    Hence, the final state in~\eqref{eq23}, which is also Bell-diagonal, takes the form:
    \begin{equation}
    \rho''_{n,j}
    =
    (\lambda''_{n,j})_{\mathrm{A}} \boldsymbol{\Phi}_{\mathrm{A}}
    +
    (\lambda''_{n,j})_{\mathrm{B}} \boldsymbol{\Phi}_{\mathrm{B}}
    +
    (\lambda''_{n,j})_{\mathrm{C}} \boldsymbol{\Phi}_{\mathrm{C}}
    +
    (\lambda''_{n,j})_{\mathrm{D}} \boldsymbol{\Phi}_{\mathrm{D}}.
    \end{equation}
%-
\section{}\label{appendix-b}
%-
    \textbf{Proof of Lemma 2:} The QBS and QU memories undergo independent dephasing. For a single-qubit state $\sigma$, define $\mathcal D_p(\sigma)=(1-p)\sigma+pZ\sigma Z$. 
    The joint dephasing operation acting on the successfully purified state $\rho^1_{n,j}$ is therefore:
    \begin{equation}
    \tilde{\rho}^1_{n,j}
    =
    \left(
    \mathcal D_{(p_3)_{n,j}}
    \otimes
    \mathcal D_{(p_4)_{n,j}}
    \right)(\rho^1_{n,j}).
    \label{eq:appendix-dephasing-both}
    \end{equation}
    Expanding the joint channel gives:
    \begin{equation}
    \begin{aligned}
    \tilde{\rho}^1_{n,j}
    ={}&
    \left(1-(p_3)_{n,j}\right)
    \left(1-(p_4)_{n,j}\right)\rho^1_{n,j}\\
    &+
    (p_3)_{n,j}\left(1-(p_4)_{n,j}\right)
    (Z\otimes I)\rho^1_{n,j}(Z\otimes I)\\
    &+
    \left(1-(p_3)_{n,j}\right)(p_4)_{n,j}
    (I\otimes Z)\rho^1_{n,j}(I\otimes Z)\\
    &+
    (p_3)_{n,j}(p_4)_{n,j}
    (Z\otimes Z)\rho^1_{n,j}(Z\otimes Z).
    \end{aligned}
    \label{eq:appendix-joint-dephasing}
    \end{equation}
    These four terms correspond to no phase flips, a phase flip on only the first qubit, a phase flip on only the second qubit, and phase flips on both qubits, respectively. \\
    A phase flip on either qubit exchanges the Bell-state projectors according to:
    \[
    \begin{aligned}
    (Z\otimes I)\boldsymbol{\Phi}_{\alpha}(Z\otimes I)
    &=\boldsymbol{\Phi}_{\beta},\quad 
    (I\otimes Z)\boldsymbol{\Phi}_{\alpha}(I\otimes Z)
    &=\boldsymbol{\Phi}_{\beta},
    \end{aligned}
    \]
    where $(\alpha,\beta)\in \{(\mathrm A,\mathrm B),(\mathrm B,\mathrm A),   (\mathrm C,\mathrm D),(\mathrm D,\mathrm C)\}$. 
    Furthermore, phase flips on both qubits leave each Bell-state projector unchanged:
    \[
    (Z\otimes Z)\boldsymbol{\Phi}_{\alpha}(Z\otimes Z)
    =
    \boldsymbol{\Phi}_{\alpha},
    \qquad
    \alpha\in\{\mathrm A,\mathrm B,\mathrm C,\mathrm D\}.
    \]
    Substituting these identities and the Bell-diagonal expansion of $\rho^1_{n,j}$ into \eqref{eq:appendix-joint-dephasing} yields:
    \begin{equation}
    \begin{aligned}
    \tilde{\rho}^1_{n,j}
    &=
    \left[
    (q_0)_{n,j}(\lambda^1_{n,j})_{\mathrm A}
    +
    (q_1)_{n,j}(\lambda^1_{n,j})_{\mathrm B}
    \right]\boldsymbol{\Phi}_{\mathrm A}\\
    &\quad+
    \left[
    (q_0)_{n,j}(\lambda^1_{n,j})_{\mathrm B}
    +
    (q_1)_{n,j}(\lambda^1_{n,j})_{\mathrm A}
    \right]\boldsymbol{\Phi}_{\mathrm B}\\
    &\quad+
    \left[
    (q_0)_{n,j}(\lambda^1_{n,j})_{\mathrm C}
    +
    (q_1)_{n,j}(\lambda^1_{n,j})_{\mathrm D}
    \right]\boldsymbol{\Phi}_{\mathrm C}\\
    &\quad+
    \left[
    (q_0)_{n,j}(\lambda^1_{n,j})_{\mathrm D}
    +
    (q_1)_{n,j}(\lambda^1_{n,j})_{\mathrm C}
    \right]\boldsymbol{\Phi}_{\mathrm D},
    \end{aligned}
    \label{eq:appendix-rho-tilde-expanded}
    \end{equation}
    where
    $
    \begin{aligned}
    (q_0)_{n,j}
    &=
    \left(1-(p_3)_{n,j}\right)
    \left(1-(p_4)_{n,j}\right)
    +
    (p_3)_{n,j}(p_4)_{n,j}\end{aligned}$,     
    $\begin{aligned} (q_1)_{n,j}
    &=
    (p_3)_{n,j}\left(1-(p_4)_{n,j}\right)
    +
    \left(1-(p_3)_{n,j}\right)(p_4)_{n,j}
    \end{aligned}
    $.
    Thus, $(q_0)_{n,j}$ is the probability of zero or two phase flips, whereas $(q_1)_{n,j}$ is the probability of exactly one phase flip. 
    Defining
    \begin{equation}
    (\tilde{\lambda}^1_{n,j})_{\alpha}
    =
    (q_0)_{n,j}(\lambda^1_{n,j})_{\alpha}
    +
    (q_1)_{n,j}(\lambda^1_{n,j})_{\beta},
    \label{eq:dephasing-coefficients-one}
    \end{equation}
    where $(\alpha,\beta)\in     \{(\mathrm A,\mathrm B),(\mathrm B,\mathrm A),       (\mathrm C,\mathrm D),(\mathrm D,\mathrm C)\}$.     
    The resulting state can be written as:
    \begin{equation}
    \begin{aligned}
    \tilde{\rho}^1_{n,j}
    ={}&
    (\tilde{\lambda}^1_{n,j})_{\mathrm A}
    \boldsymbol{\Phi}_{\mathrm A}
    +
    (\tilde{\lambda}^1_{n,j})_{\mathrm B}
    \boldsymbol{\Phi}_{\mathrm B}+
    (\tilde{\lambda}^1_{n,j})_{\mathrm C}
    \boldsymbol{\Phi}_{\mathrm C}
    +
    (\tilde{\lambda}^1_{n,j})_{\mathrm D}
    \boldsymbol{\Phi}_{\mathrm D}.
    \end{aligned}
    \label{eq:appendix-dephased-state}
    \end{equation}
    Since $(q_0)_{n,j},(q_1)_{n,j}\geq 0$ and $(q_0)_{n,j}+(q_1)_{n,j}=1$, the updated coefficients are nonnegative and sum to one. Hence, the shared state remains Bell diagonal after one successful purification round, and the subsequent storage interval, with the coefficients stated in Lemma 2.
%-
\section{}\label{appendix-d}
%-
    \textbf{Proof of Proposition 1:} 
    Consider an active link $(n,j)$ under the stated steady-state storage assumptions. Each generated pair occupies one QBS memory slot for the initial storage duration $t_{n,j}$. Since the generation rate is $r_{n,j}$, the corresponding average QBS memory occupancy is $r_{n,j}t_{n,j}$.  
    The rate of successfully distributed raw entangled pairs before purification is $R_{n,j}^{(0)}=r_{n,j}s_{n,j}$.
    For the purification round $k$, the input pair rate is $R_{n,j}^{(k-1)} = r_{n,j}s_{n,j}\eta_{n,j}^{(k-1)}$. Since each purification attempt consumes two input pairs, the attempt rate is  $R_{n,j}^{(k-1)}/2$. 
    After the target qubits are measured and released, one control qubit at each endpoint remains stored for the classical communication interval $\tau_{n,j}$ defined in Section~\ref{deco}. This storage occurs for both successful and unsuccessful attempts, since the outcome is determined after the measurement results are exchanged. Multiplying the attempt rate by this storage duration gives the average memory occupancy contributed by round $k$ at either endpoint:
    \[
    m_{n,j}^{(k)}
    =
    \frac{R_{n,j}^{(k-1)}\tau_{n,j}}{2}
    =
    \frac{r_{n,j}s_{n,j}\tau_{n,j}}{2}
    \eta_{n,j}^{(k-1)}.
    \] 
    Summing these contributions over all $K_{n,j}$ rounds yields the average memory occupancy at QU $j$:
    \begin{equation}
    m_{n,j}^{j}
    =
    \sum_{k=1}^{K_{n,j}}m_{n,j}^{(k)}
    =
    \frac{r_{n,j}s_{n,j}\tau_{n,j}}{2}
    \sum_{\ell=0}^{K_{n,j}-1}
    \eta_{n,j}^{(\ell)}.
    \label{eq:proof-memory-qu}
    \end{equation}
    Adding the initial storage contribution at QBS $n$ gives:
    \begin{equation}
    m_{n,j}^{n}
    =
    r_{n,j}t_{n,j}
    +
    \frac{r_{n,j}s_{n,j}\tau_{n,j}}{2}
    \sum_{\ell=0}^{K_{n,j}-1}
    \eta_{n,j}^{(\ell)}.
    \label{eq:proof-memory-qbs}
    \end{equation}
    For $K_{n,j}=0$, no purification storage is required, and the sums are zero.

\bibliographystyle{IEEEtran}
\balance
\bibliography{ref}
\end{document}